\def\extendedversion{1}
\AddToHook{env/acks/before}{\clearpage}
\AddToHook{env/acks/end}{%
  \par
  ChatGPT assisted with polishing the manuscript, preparing some experiment scripts, and consistency checks. The authors are responsible for the ideas, research, methods, analysis and results.
  \par
}
\AddToHook{env/acks/after}{%
  \let\arxivSavedClearpage\clearpage
  \def\clearpage{\let\clearpage\arxivSavedClearpage}%
}
\ifdefined\extendedversion
\documentclass[manuscript,nonacm,10pt]{acmart}
\usepackage{longtable,float}
\else
\documentclass[sigconf,nonacm]{acmart}
\usepackage{pvldb}

\fi
\usepackage{amsmath,booktabs,graphicx}
\usepackage{algorithm,algpseudocode}
\usepackage{balance}
\usepackage{xcolor}
\graphicspath{{figures/}}
\usepackage{pgfplots}
\usepackage{pgfplotstable}
\usepgfplotslibrary{groupplots}
\pgfplotsset{compat=1.18,paper axis/.style={grid=major,grid style={gray!15},
  tick label style={font=\small},label style={font=\small},title style={font=\small\bfseries},
  legend style={font=\small,draw=none,fill=white,fill opacity=.95,text opacity=1},legend cell align=left}}
\pgfplotstableread{
x rate tail
0.8425 232.5581 0.5030
0.8875 234.7418 0.4710
0.9325 234.1920 0.5030
0.9775 230.4147 0.4790
1.0225 220.2643 0.5110
1.0675 235.8491 0.4550
1.1125 227.7904 0.5270
1.1575 239.2344 0.4790
1.8425 278.5515 0.4630
1.8875 273.2240 0.4470
1.9325 264.5503 0.4550
1.9775 224.2152 0.6870
2.0225 267.3797 0.4870
2.0675 282.4859 0.4390
2.1125 250.6266 0.5110
2.1575 267.3797 0.4790
2.8425 128.2051 0.5670
2.8875 129.7017 0.5430
2.9325 132.1004 0.5430
2.9775 131.0616 0.5590
3.0225 127.8772 0.5910
3.0675 129.8701 0.5670
3.1125 127.0648 0.5910
3.1575 124.2236 0.5830
3.8425 304.8780 0.2390
3.8875 313.4796 0.2470
3.9325 312.5000 0.2230
3.9775 320.5128 0.2230
4.0225 306.7485 0.2310
4.0675 313.4796 0.2310
4.1125 303.9514 0.2310
4.1575 304.8780 0.2390
}\StressTrials
\pgfplotstableread{
x rate tail
1 233.3751 0.4910
2 267.3797 0.4710
3 128.9534 0.5670
4 309.6242 0.2310
}\StressMedians
\pgfplotstableread{
late small medium large
0 -35.817 -31.710 -29.407
1 -32.935 -19.616 1.139
5 -26.882 -8.667 16.499
10 -16.728 -3.963 29.043
20 -18.134 1.343 27.165
40 -3.010 -8.577 24.293
60 -0.641 -15.739 24.388
80 -0.175 -17.940 24.484
100 2.433 -20.721 24.348
}\SlotsWrites
\pgfplotstableread{
late small medium large
0 -29.111 -30.978 -25.621
1 -40.641 -30.264 -19.154
5 -38.732 -20.906 -5.687
10 -32.218 -17.290 -0.607
20 -29.641 -13.599 7.046
40 -16.414 -17.468 12.148
60 -11.556 -19.334 14.739
80 -9.789 -22.006 17.829
100 -6.498 -23.977 18.548
}\SlotsShort
\pgfplotstableread{
late small medium large
0 -12.311 -22.304 -19.232
1 -26.501 -26.834 -22.310
5 -25.569 -28.648 -22.415
10 -23.488 -28.750 -21.319
20 -25.063 -28.943 -17.701
40 -23.418 -30.417 -13.202
60 -21.020 -30.162 -9.523
80 -19.674 -30.533 -7.561
100 -17.194 -29.918 -5.122
}\SlotsWide

\newcommand{\ObservedReplayRows}{%
Ocean I & 64 & W & F & 384.2 & 603.0 & 588.3 & 614.4 & \textemdash \\%
Ocean I & 64 & R10 & F & 168.9 & 193.2 & 190.7 & 195.0 & \textemdash \\%
Ocean I & 256 & W & F & 179.5 & 401.9 & 583.2 & 600.3 & \textemdash \\%
Ocean I & 256 & R10 & F & 119.0 & 174.6 & 193.1 & 195.0 & \textemdash \\%
Ocean II & 64 & W & E & 368.2 & 603.2 & 587.2 & 613.9 & \textemdash \\%
Ocean II & 64 & R10 & E & 124.5 & 138.4 & 137.4 & 136.5 & \textemdash \\%
Ocean II & 256 & W & E & 159.7 & 316.8 & 564.6 & 595.1 & \textemdash \\%
Ocean II & 256 & R10 & E & 92.1 & 120.6 & 137.8 & 139.3 & \textemdash \\%
Citi Bike & 64 & W & E & 469.2 & 638.5 & 631.9 & 635.6 & \textemdash \\%
Citi Bike & 64 & R10 & E & 327.4 & 391.0 & 388.8 & 398.2 & \textemdash \\%
Citi Bike & 256 & W & E & 248.6 & 633.3 & 630.9 & 623.3 & \textemdash \\%
Citi Bike & 256 & R10 & E & 201.6 & 376.4 & 416.8 & 408.8 & \textemdash \\%
Binance & 4 & W & F & 664.4 & 669.9 & 667.5 & 674.8 & 667.2 \\%
Binance & 4 & R10 & F & 438.1 & 375.0 & 373.8 & 338.2 & 420.6 \\%
Binance & 64 & W & F & 674.7 & 669.7 & 678.5 & 679.1 & 664.4 \\%
Binance & 64 & R10 & F & 497.9 & 494.5 & 499.9 & 485.1 & 191.9 \\%
Binance & 256 & W & F & 672.2 & 669.9 & 679.6 & 675.1 & 666.0 \\%
Binance & 256 & R10 & F & 454.1 & 502.7 & 505.1 & 500.5 & 72.8 \\%
NOAA temperatures & 4 & W & E & 634.6 & 652.8 & 632.5 & 657.1 & 64.0 \\%
NOAA temperatures & 4 & W & F & 626.0 & 644.0 & 628.2 & 642.7 & 59.6 \\%
NOAA temperatures & 4 & R10 & E & 39.4 & 39.6 & 39.9 & 39.8 & 26.7 \\%
NOAA temperatures & 4 & R10 & F & 39.6 & 39.6 & 40.0 & 39.7 & 26.3 \\%
NOAA temperatures & 64 & W & E & 477.0 & 661.6 & 654.2 & 654.5 & 12.0 \\%
NOAA temperatures & 64 & W & F & 482.6 & 666.3 & 647.8 & 658.2 & 10.9 \\%
NOAA temperatures & 64 & R10 & E & 38.7 & 39.7 & 40.2 & 40.3 & 9.9 \\%
NOAA temperatures & 64 & R10 & F & 38.9 & 40.0 & 40.2 & 40.3 & 9.2 \\%
NOAA original & 4 & W & E & 605.5 & 618.6 & 601.3 & 626.9 & \textemdash \\%
NOAA original & 4 & W & F & 592.8 & 611.3 & 592.2 & 624.2 & \textemdash \\%
NOAA original & 4 & R10 & E & 39.4 & 40.3 & 40.3 & 40.3 & \textemdash \\%
NOAA original & 4 & R10 & F & 40.8 & 40.7 & 40.3 & 40.8 & \textemdash \\%
NOAA original & 64 & W & E & 442.2 & 633.1 & 613.5 & 626.6 & \textemdash \\%
NOAA original & 64 & W & F & 446.7 & 635.6 & 614.0 & 623.8 & \textemdash \\%
NOAA original & 64 & R10 & E & 40.1 & 40.6 & 40.7 & 40.5 & \textemdash \\%
NOAA original & 64 & R10 & F & 40.0 & 40.5 & 40.8 & 39.7 & \textemdash \\%
NOAA ordinal & 4 & W & E & \textemdash & \textemdash & 590.5 & \textemdash & 59.3 \\%
NOAA ordinal & 4 & W & F & \textemdash & \textemdash & 592.0 & \textemdash & 62.9 \\%
NOAA ordinal & 4 & R10 & E & \textemdash & \textemdash & 39.8 & \textemdash & 25.6 \\%
NOAA ordinal & 4 & R10 & F & \textemdash & \textemdash & 40.1 & \textemdash & 25.8 \\%
NOAA ordinal & 64 & W & E & \textemdash & \textemdash & 618.2 & \textemdash & 17.1 \\%
NOAA ordinal & 64 & W & F & \textemdash & \textemdash & 616.9 & \textemdash & 14.7 \\%
NOAA ordinal & 64 & R10 & E & \textemdash & \textemdash & 40.4 & \textemdash & 12.8 \\%
NOAA ordinal & 64 & R10 & F & \textemdash & \textemdash & 39.8 & \textemdash & 11.5 \\%
}

\pgfplotstableread{
x compressed rotated compressedBytes rotatedBytes
1 59.633643505596744 628.1994906613896 3.2245411113904954 17.733970329394015
2 667.2309778791082 667.5493320781804 8.964192708333334 17.253580729166668
}\CompressionPlotData

\pgfplotstableread{
y median p95 writes mixed
1 665 10213 45.11638 11.31900
2 8682 9059 78.46204 13.92037
3 7.0 87 -0.67663 10.71005
}\FieldDepthPlotData
\pgfplotstableread{
x small large
1 -2.57105 -1.33274
2 -2.06145 -0.83303
3 6.50140 24.99340
4 8.15240 23.53247
}\PatternWrites
\pgfplotstableread{
x small large
1 1.31410 8.01692
2 2.66216 9.15497
3 1.26748 10.01526
4 2.65562 7.94423
}\PatternMixed
\newcommand{\PatternReplayRows}{%
64 & 10 & W & Near & Scattered & 711.1 & 752.8 & 748.2 & 740.1 & -0.1 \\%
64 & 10 & W & Near & Burst & 707.7 & 761.0 & 751.1 & 744.0 & -1.2 \\%
64 & 10 & W & Deep & Scattered & 668.1 & 710.4 & 726.5 & 724.4 & +1.8 \\%
64 & 10 & W & Deep & Burst & 685.5 & 728.2 & 731.9 & 732.7 & +0.5 \\%
64 & 10 & R10 & Near & Scattered & 249.4 & 255.2 & 261.9 & 259.7 & +2.8 \\%
64 & 10 & R10 & Near & Burst & 253.8 & 264.3 & 263.4 & 263.0 & -0.2 \\%
64 & 10 & R10 & Deep & Scattered & 242.2 & 250.2 & 249.4 & 256.4 & -0.6 \\%
64 & 10 & R10 & Deep & Burst & 242.5 & 251.7 & 251.9 & 254.3 & -0.6 \\%
64 & 50 & W & Near & Scattered & 571.6 & 733.4 & 721.0 & 725.6 & -2.6 \\%
64 & 50 & W & Near & Burst & 569.7 & 746.3 & 723.6 & 716.8 & -2.1 \\%
64 & 50 & W & Deep & Scattered & 497.3 & 596.5 & 634.2 & 658.9 & +6.5 \\%
64 & 50 & W & Deep & Burst & 501.2 & 588.1 & 636.0 & 663.7 & +8.2 \\%
64 & 50 & R10 & Near & Scattered & 233.2 & 255.4 & 260.1 & 254.9 & +1.3 \\%
64 & 50 & R10 & Near & Burst & 229.5 & 253.7 & 258.4 & 257.3 & +2.7 \\%
64 & 50 & R10 & Deep & Scattered & 201.7 & 217.9 & 221.0 & 223.0 & +1.3 \\%
64 & 50 & R10 & Deep & Burst & 204.1 & 219.3 & 225.2 & 224.1 & +2.7 \\%
256 & 10 & W & Near & Scattered & 623.8 & 758.5 & 753.4 & 747.9 & -0.1 \\%
256 & 10 & W & Near & Burst & 632.8 & 749.4 & 766.5 & 751.2 & +2.0 \\%
256 & 10 & W & Deep & Scattered & 532.5 & 681.6 & 744.0 & 719.2 & +8.6 \\%
256 & 10 & W & Deep & Burst & 545.1 & 681.9 & 734.7 & 729.0 & +7.6 \\%
256 & 10 & R10 & Near & Scattered & 218.5 & 237.8 & 258.8 & 258.8 & +8.2 \\%
256 & 10 & R10 & Near & Burst & 232.1 & 259.6 & 261.2 & 257.2 & +0.1 \\%
256 & 10 & R10 & Deep & Scattered & 202.6 & 242.5 & 243.5 & 254.3 & +2.9 \\%
256 & 10 & R10 & Deep & Burst & 205.8 & 247.4 & 247.0 & 254.9 & +1.3 \\%
256 & 50 & W & Near & Scattered & 386.5 & 729.9 & 720.9 & 716.3 & -1.3 \\%
256 & 50 & W & Near & Burst & 385.3 & 734.6 & 726.1 & 715.6 & -0.8 \\%
256 & 50 & W & Deep & Scattered & 239.3 & 495.9 & 620.9 & 651.0 & +25.0 \\%
256 & 50 & W & Deep & Burst & 241.7 & 496.2 & 612.0 & 651.0 & +23.5 \\%
256 & 50 & R10 & Near & Scattered & 179.6 & 238.1 & 258.0 & 253.5 & +8.0 \\%
256 & 50 & R10 & Near & Burst & 179.7 & 236.7 & 259.7 & 254.9 & +9.2 \\%
256 & 50 & R10 & Deep & Scattered & 143.3 & 210.4 & 230.6 & 237.9 & +10.0 \\%
256 & 50 & R10 & Deep & Burst & 147.1 & 214.1 & 232.2 & 239.3 & +7.9 \\%
}

\newcommand{\WriteDiagnosticHeadline}{%
Ocean I & 3,409 & 52.52 & 2.42 & 5.44 \\%
Ocean II & 5,395 & 82.38 & 2.69 & 5.12 \\%
Citi Bike & 24 & 0.29 & 0.21 & 0.04 \\%
Synthetic near & 44 & 0.34 & 0.33 & 0.04 \\%
Synthetic deep & 4,048 & 31.62 & 1.59 & 5.43 \\%
}
\newcommand{\WriteDepthMemoryRows}{%
Ocean I & 64 & Packed & 645.6 & 86.8 & 9.95 & 1.01 & 3.28 \\%
Ocean I & 64 & Rotated & 496.0 & 85.3 & 1.10 & 1.06 & 3.30 \\%
Ocean I & 64 & Slotted & 673.5 & 85.5 & 1.30 & 1.18 & 3.72 \\%
Ocean I & 256 & Packed & 3,408.8 & 75.3 & 52.52 & 1.03 & 4.59 \\%
Ocean I & 256 & Rotated & 3,168.6 & 73.3 & 2.42 & 1.25 & 4.97 \\%
Ocean I & 256 & Slotted & 2,824.2 & 76.1 & 5.44 & 1.30 & 5.78 \\%
Ocean II & 64 & Packed & 497.3 & 93.0 & 7.59 & 1.00 & 3.19 \\%
Ocean II & 64 & Rotated & 375.3 & 88.0 & 1.14 & 1.02 & 3.09 \\%
Ocean II & 64 & Slotted & 541.7 & 93.4 & 1.03 & 1.19 & 3.72 \\%
Ocean II & 256 & Packed & 5,395.3 & 88.9 & 82.38 & 1.19 & 4.98 \\%
Ocean II & 256 & Rotated & 4,401.0 & 76.3 & 2.69 & 1.05 & 4.02 \\%
Ocean II & 256 & Slotted & 2,680.4 & 82.0 & 5.12 & 1.34 & 5.30 \\%
Citi Bike & 64 & Packed & 22.7 & 50.0 & 0.28 & 1.01 & 2.52 \\%
Citi Bike & 64 & Rotated & 22.4 & 50.3 & 0.18 & 1.07 & 2.55 \\%
Citi Bike & 64 & Slotted & 22.3 & 50.1 & 0.03 & 1.14 & 2.70 \\%
Citi Bike & 256 & Packed & 23.6 & 50.0 & 0.29 & 1.00 & 2.20 \\%
Citi Bike & 256 & Rotated & 23.5 & 50.0 & 0.21 & 1.25 & 2.69 \\%
Citi Bike & 256 & Slotted & 23.6 & 48.7 & 0.04 & 1.25 & 3.08 \\%
Synthetic near & 64 & Packed & 43.3 & 50.0 & 0.34 & 0.32 & 0.95 \\%
Synthetic near & 64 & Rotated & 43.3 & 50.4 & 0.28 & 0.38 & 1.06 \\%
Synthetic near & 64 & Slotted & 43.3 & 50.2 & 0.04 & 0.38 & 1.16 \\%
Synthetic near & 256 & Packed & 43.8 & 37.6 & 0.34 & 1.00 & 2.16 \\%
Synthetic near & 256 & Rotated & 44.0 & 39.4 & 0.33 & 1.00 & 2.06 \\%
Synthetic near & 256 & Slotted & 43.8 & 54.0 & 0.04 & 1.25 & 2.72 \\%
Synthetic deep & 64 & Packed & 1,860.5 & 74.5 & 14.54 & 0.31 & 1.41 \\%
Synthetic deep & 64 & Rotated & 1,830.6 & 74.3 & 0.95 & 0.38 & 1.48 \\%
Synthetic deep & 64 & Slotted & 1,647.9 & 74.1 & 1.61 & 0.39 & 1.73 \\%
Synthetic deep & 256 & Packed & 4,047.8 & 56.7 & 31.62 & 1.09 & 3.16 \\%
Synthetic deep & 256 & Rotated & 3,916.0 & 57.0 & 1.59 & 1.09 & 4.09 \\%
Synthetic deep & 256 & Slotted & 5,557.6 & 68.1 & 5.43 & 1.29 & 3.92 \\%
}
\newcommand{\WriteAllocationRows}{%
Ocean I & 64 & Packed & 4 & 0.2 & 784 & 4.1 & 20 & 6.4 & 705.9 & 24.0 \\%
Ocean I & 64 & Rotated & 4 & 3.1 & 770 & 5.2 & 20 & 9.5 & 700.1 & 39.3 \\%
Ocean I & 64 & Slotted & 4 & 0.4 & 790 & 4.3 & 24 & 5.8 & 713.7 & 28.8 \\%
Ocean I & 256 & Packed & 2 & 0.1 & 584 & 5.3 & 4 & 7.4 & 2,099.5 & 19.2 \\%
Ocean I & 256 & Rotated & 2 & 10.0 & 502 & 5.8 & 4 & 17.9 & 1,928.5 & 27.0 \\%
Ocean I & 256 & Slotted & 2 & 1.0 & 550 & 5.6 & 4 & 23.5 & 2,001.1 & 19.2 \\%
Ocean II & 64 & Packed & 2 & 0.1 & 912 & 4.5 & 24 & 5.1 & 816.3 & 28.8 \\%
Ocean II & 64 & Rotated & 2 & 3.0 & 802 & 5.2 & 20 & 10.0 & 723.9 & 39.1 \\%
Ocean II & 64 & Slotted & 4 & 1.1 & 934 & 4.4 & 26 & 5.4 & 844.0 & 31.2 \\%
Ocean II & 256 & Packed & 2 & 0.2 & 900 & 5.1 & 4 & 8.8 & 3,220.8 & 19.2 \\%
Ocean II & 256 & Rotated & 0 & \textemdash & 614 & 5.0 & 4 & 23.4 & 2,201.5 & 35.3 \\%
Ocean II & 256 & Slotted & 2 & 0.9 & 628 & 6.9 & 4 & 20.4 & 2,306.5 & 19.2 \\%
Citi Bike & 64 & Packed & 16 & 0.2 & 16 & 7.6 & 0 & \textemdash & 16.0 & 0.0 \\%
Citi Bike & 64 & Rotated & 16 & 3.2 & 18 & 7.4 & 0 & \textemdash & 18.0 & 0.0 \\%
Citi Bike & 64 & Slotted & 16 & 0.6 & 18 & 8.7 & 0 & \textemdash & 18.0 & 0.0 \\%
Citi Bike & 256 & Packed & 4 & 0.2 & 4 & 28.4 & 0 & \textemdash & 16.0 & 0.0 \\%
Citi Bike & 256 & Rotated & 4 & 10.9 & 6 & 16.0 & 0 & \textemdash & 23.9 & 0.0 \\%
Citi Bike & 256 & Slotted & 4 & 2.5 & 4 & 19.7 & 0 & \textemdash & 16.0 & 0.0 \\%
Synthetic near & 64 & Packed & 4 & 0.5 & 4 & 7.4 & 0 & \textemdash & 16.0 & 0.0 \\%
Synthetic near & 64 & Rotated & 4 & 3.0 & 4 & 8.3 & 0 & \textemdash & 16.0 & 0.0 \\%
Synthetic near & 64 & Slotted & 4 & 2.1 & 4 & 10.8 & 0 & \textemdash & 16.0 & 0.0 \\%
Synthetic near & 256 & Packed & 2 & 0.2 & 2 & 25.3 & 0 & \textemdash & 21.3 & 0.0 \\%
Synthetic near & 256 & Rotated & 0 & \textemdash & 0 & \textemdash & 0 & \textemdash & 0.0 & 0.0 \\%
Synthetic near & 256 & Slotted & 2 & 2.4 & 2 & 13.4 & 0 & \textemdash & 21.3 & 0.0 \\%
Synthetic deep & 64 & Packed & 2 & 0.8 & 132 & 3.7 & 4 & 10.5 & 448.2 & 19.2 \\%
Synthetic deep & 64 & Rotated & 2 & 3.4 & 134 & 4.1 & 4 & 14.8 & 455.1 & 37.3 \\%
Synthetic deep & 64 & Slotted & 2 & 0.6 & 136 & 5.3 & 4 & 6.8 & 471.8 & 19.2 \\%
Synthetic deep & 256 & Packed & 2 & 0.2 & 178 & 5.2 & 2 & 7.3 & 1,748.9 & 25.6 \\%
Synthetic deep & 256 & Rotated & 0 & \textemdash & 174 & 6.4 & 2 & 19.2 & 1,712.6 & 39.9 \\%
Synthetic deep & 256 & Slotted & 2 & 1.9 & 66 & 7.1 & 0 & \textemdash & 728.2 & 0.0 \\%
}
\pgfplotstableread{
x oceanI oceanII citi near deep
0 3.014639883623758 5.294540005619205 0.00778816199376947 0.016276041666666668 0.0
1 10.84527531028506 8.634845315768114 52.93613707165109 9.309895833333334 0.08138020833333333
2 15.766504689095918 12.715012643211688 84.39252336448598 39.436848958333336 0.2766927083333333
3 27.261753690922035 23.625636062810226 97.08333333333333 100.0 0.8951822916666666
4 46.8042960165898 36.81203758623919 99.76635514018692 100.0 3.90625
5 57.62790553715683 39.44994224705772 99.94937694704049 100.0 19.384765625
6 67.89439475068866 39.44994224705772 100.0 100.0 100.0
7 100.0 100.0 100.0 100.0 100.0
8 100.0 100.0 100.0 100.0 100.0
}\DiagnosticDepthData
\pgfplotstableread{
x packed rotated slotted
0 5.000305082677406 4.4542070901214235 4.445054609799256
10 4.99725425590335 4.969796814936847 1.226432363170419
20 2.4650680334370616 4.972847641710904 2.2484593324791016
30 0.0 4.969796814936847 4.445054609799256
40 0.0 4.969796814936847 4.4420037830252
50 0.0 4.972847641710904 4.4420037830252
60 0.0 4.969796814936847 4.445054609799256
70 0.0 4.972847641710904 4.4420037830252
80 0.0 1.0799926780157423 4.4420037830252
90 86.16450057965709 58.7314662273476 64.4639697357984
100 1.3728720483250962 0.9366038196351212 0.9579596070535115
}\DiagnosticOccupancyData
\newcommand{\RangeDiagnosticHeadline}{%
256 & Original mixed replay & 5.10 & 2.44 & 2.67 \\%
256 & Read-only, original boundaries & 4.85 & 2.38 & 2.48 \\%
256 & Read-only, identical boundaries & 2.19 & 2.27 & 2.49 \\%
256 & Mixed, ordinary scratch allocation & 5.28 & 2.73 & 2.77 \\%
256 & Mixed, common scratch allocation & 2.44 & 2.52 & 2.73 \\%
64 & Original mixed replay & 4.15 & 4.21 & 3.70 \\%
}
\newcommand{\RangePhaseRows}{%
64 & Matched snapshot & Packed & 15.14 & 5.15 & 1.00 & 56.88 & 1.33 & 0.23 & 0.07 \\%
64 & Matched snapshot & Rotated & 15.14 & 5.15 & 1.00 & 56.88 & 1.31 & 0.26 & 0.08 \\%
64 & Matched snapshot & Slotted & 15.14 & 5.15 & 1.00 & 56.88 & 2.06 & 0.23 & 0.07 \\%
64 & Mixed & Packed & 9.14 & 5.15 & 2.74 & 176.94 & 1.01 & 0.14 & 1.48 \\%
64 & Mixed & Rotated & 9.25 & 5.15 & 2.77 & 175.92 & 0.93 & 0.16 & 1.51 \\%
64 & Mixed & Slotted & 10.09 & 5.15 & 3.91 & 224.52 & 1.49 & 0.16 & 0.35 \\%
64 & Original snapshot & Packed & 12.68 & 5.15 & 2.89 & 186.07 & 1.23 & 0.19 & 1.41 \\%
64 & Original snapshot & Rotated & 13.65 & 5.15 & 2.88 & 183.20 & 1.12 & 0.23 & 1.56 \\%
64 & Original snapshot & Slotted & 14.14 & 5.15 & 4.89 & 281.00 & 1.75 & 0.21 & 0.42 \\%
256 & Matched snapshot & Packed & 4.34 & 5.15 & 1.00 & 227.50 & 0.45 & 0.07 & 0.15 \\%
256 & Matched snapshot & Rotated & 4.34 & 5.15 & 1.00 & 227.50 & 0.50 & 0.08 & 0.15 \\%
256 & Matched snapshot & Slotted & 4.34 & 5.15 & 1.00 & 227.50 & 0.75 & 0.07 & 0.14 \\%
256 & Mixed, common buffer & Packed & 3.03 & 5.15 & 1.00 & 384.00 & 0.45 & 0.05 & 0.17 \\%
256 & Mixed, common buffer & Rotated & 3.04 & 5.15 & 1.00 & 384.00 & 0.49 & 0.07 & 0.17 \\%
256 & Mixed, common buffer & Slotted & 3.23 & 5.15 & 1.00 & 384.00 & 0.70 & 0.06 & 0.17 \\%
256 & Mixed & Packed & 3.03 & 5.15 & 1.53 & 392.99 & 0.46 & 0.05 & 2.94 \\%
256 & Mixed & Rotated & 3.04 & 5.15 & 2.04 & 518.71 & 0.55 & 0.07 & 0.27 \\%
256 & Mixed & Slotted & 3.23 & 5.15 & 1.60 & 360.80 & 0.69 & 0.06 & 0.23 \\%
256 & Original snapshot & Packed & 3.53 & 5.15 & 1.53 & 392.99 & 0.41 & 0.05 & 2.81 \\%
256 & Original snapshot & Rotated & 4.53 & 5.15 & 2.53 & 644.37 & 0.51 & 0.08 & 0.28 \\%
256 & Original snapshot & Slotted & 4.34 & 5.15 & 1.89 & 431.46 & 0.68 & 0.07 & 0.22 \\%
}
\pgfplotstableread{
x lookup materialize scratch other
1 0.455443622215441 0.04923581019224901 2.9420964296612757 1.8282241379310347
2 0.545160054928288 0.06749977113213304 0.2657918828196521 1.846548291119927
3 0.6921331248092768 0.05517424473603906 0.22520598108025636 1.7974866493744273
4 0.4513171345743058 0.05063060726274031 0.17233750381446444 1.7607147543484896
5 0.494688663411657 0.06724916081782117 0.1693622215440952 1.7886999542264261
6 0.7004096734818431 0.05502044552944767 0.16714983216356422 1.802420048825145
}\DiagnosticRangeData

\newcommand{\LinuxHeadline}{%
Ocean II, writes & 55.9 & +41.8\% & +48.6\% \\
Citi Bike, writes & 102.1 & -2.1\% & -0.6\% \\
Citi Bike, mixed & 57.3 & +12.5\% & +9.9\% \\
}
\newcommand{\LinuxAbsoluteRows}{%
Ocean II, writes & Packed & 55.9 & 55.9 & 12.295 & 1217.5 \\
Ocean II, writes & Rotated & 79.7 & 79.7 & 6.469 & 1076.9 \\
Ocean II, writes & Slotted & 83.6 & 83.6 & 5.797 & 1377.1 \\
Citi Bike, writes & Packed & 102.1 & 102.1 & 3.575 & 1026.6 \\
Citi Bike, writes & Rotated & 100.7 & 100.7 & 3.758 & 1283.9 \\
Citi Bike, writes & Slotted & 101.5 & 101.5 & 3.607 & 1283.1 \\
Citi Bike, mixed & Packed & 57.3 & 52.0 & 8.399 & 1026.6 \\
Citi Bike, mixed & Rotated & 64.3 & 58.4 & 6.229 & 1283.9 \\
Citi Bike, mixed & Slotted & 64.1 & 58.3 & 6.110 & 1283.1 \\
}
\newcommand{\LinuxPairedRows}{%
Ocean II, writes & Rotated / Packed & +41.8\% & [+36.9, +50.9] & 6/0/0 & +89.1\% \\
Ocean II, writes & Slotted / Packed & +48.6\% & [+45.2, +96.3] & 6/0/0 & +109.5\% \\
Ocean II, writes & Slotted / Rotated & +5.4\% & [-1.4, +42.2] & 4/0/2 & +12.9\% \\
Citi Bike, writes & Rotated / Packed & -2.1\% & [-4.1, +2.3] & 2/0/4 & -4.5\% \\
Citi Bike, writes & Slotted / Packed & -0.6\% & [-12.8, -0.3] & 0/0/6 & -1.2\% \\
Citi Bike, writes & Slotted / Rotated & +0.9\% & [-12.9, +3.7] & 4/0/2 & +3.1\% \\
Citi Bike, mixed & Rotated / Packed & +12.5\% & [+2.3, +21.5] & 6/0/0 & +34.3\% \\
Citi Bike, mixed & Slotted / Packed & +9.9\% & [-0.2, +19.5] & 5/0/1 & +28.4\% \\
Citi Bike, mixed & Slotted / Rotated & -0.3\% & [-9.2, +3.4] & 3/0/3 & +0.9\% \\
}

\definecolor{rotation}{HTML}{007D69}
\definecolor{packedblue}{HTML}{2D6394}
\definecolor{original}{HTML}{526174}
\definecolor{readorange}{HTML}{AB551E}
\newcommand{\command}[1]{\texttt{#1}}
\ifdefined\extendedversion
\newcommand{\patternresults}{Table~\ref{tab:all-patterns}}
\newcommand{\recordedresults}{Table~\ref{tab:all-observed}}
\newcommand{\diagnosticresults}{Tables~\ref{tab:all-write-depth-memory}--\ref{tab:all-range-phases}}
\else
\newcommand{\patternresults}{Supplementary Table~S1}
\newcommand{\recordedresults}{Supplementary Table~S2}
\newcommand{\diagnosticresults}{Supplementary Tables~S3--S5}
\fi

\newcommand{\plotslotted}[1]{%
  \addplot[original,thick,dashed,mark=triangle*,mark size=1.15pt] table[x=late,y=small]{#1};
  \addplot[packedblue,thick,mark=square*,mark size=1pt] table[x=late,y=medium]{#1};
  \addplot[rotation,very thick,mark=*,mark size=1pt] table[x=late,y=large]{#1};}

\hypersetup{pdftitle={Mutable Chunk Layouts for Time-Series Backfill: An Experimental Study},pdfauthor={Franky Lam, Raymond K. Wong}}
\begin{document}
\ifdefined\extendedversion
\title[Mutable Chunk Layouts for Time-Series Backfill: An Experimental Study]{Mutable Chunk Layouts for Time-Series Backfill: An Experimental Study}
\subtitle{Extended version}
\else
\title[Mutable Chunk Layouts for Time-Series Backfill: An Experimental Study]{Mutable Chunk Layouts for Time-Series Backfill: An Experimental Study [Experiment, Analysis \& Benchmark]}
\fi
\author{Franky Lam}
\affiliation{\institution{Oracle}\city{Seattle}\state{WA}\country{USA}}
\email{franky.lam@oracle.com}
\author{Raymond K. Wong}
\affiliation{\department{School of Computer Science \& Engineering}\institution{UNSW Sydney}\city{Sydney}\state{NSW}\country{Australia}}
\email{ray.wong@unsw.edu.au}
\begin{abstract}
We compare three mutable chunk layouts for out-of-order writes in Redis Time Series: packed arrays that shift samples, slotted arrays that shift compact identifiers, and rotated blocks that propagate displaced samples through circular lists. Under matched allocation policies and chunk budgets, rotation on Apple Silicon improves write throughput over packed storage by 45\% and 78\% on two ocean glider recoveries at 256 KiB; slotted storage is slightly faster. Diagnostics show 22-fold and 31-fold reductions in rotation's ordinary insertion movement, alongside additional copying during buffer growth. In a Citi Bike completion-order replay, 78\% of writes arrive late but the median late insertion shifts only seven packed samples, and write throughput is similar across layouts. A targeted Linux/x86-64 replay preserves this contrast, with a 42\% rotation gain on the second ocean recovery and comparable Citi Bike write rates. An Apple Silicon intervention attributes most of an apparent range-read advantage to iterator scratch allocation. Weather and market traces provide references against stock compressed Redis. A cost framework separates logical movement, metadata, growth, splitting and range access. The results show why late-arrival percentage alone is insufficient and how insertion depth and engine maintenance costs affect layout choice.
\end{abstract}
\maketitle
\ifdefined\extendedversion\else
\vldbtopmatter
\fi

\section{Introduction}\label{sec:intro}
Consider a telemetry series that has live samples through noon. A repair job later inserts observations from the preceding morning while dashboards continue to query the series. Each write targets the historical chunk that owns its timestamp and must become visible to subsequent queries when the write completes. A packed chunk keeps range reads simple by arranging samples in timestamp order, but an insertion shifts the suffix after its sorted position. Binary search reduces lookup cost without reducing this movement. Redis documents historical ingestion as a distinct performance workload~\cite{redisBackfill}.

The fraction of samples arriving late is an incomplete description of this work. A late insertion near the end of its destination chunk may move only a few samples; one near the beginning can shift most of the chunk. We therefore examine \emph{within-chunk insertion depth} together with chunk size, arrival grouping and the read workload. The same lateness percentage can lead to different update costs when chunk boundaries, occupancy or arrival distances change.

We study three alternatives. Packed storage provides contiguous reads but shifts full samples during historical insertion. Slotted storage shifts compact identifiers while leaving existing payloads in place. Rotated blocks reduce the number of relocated samples through circular ordering within blocks. These choices trade movement, metadata, lookup and scan costs, and their relative performance also depends on growth and splitting. A compact identifier array can move more items yet write fewer bytes; a layout that saves update work can also require more work to return an ordered range.

We implement and compare these layouts in Redis Time Series under matched allocation policies and chunk budgets. The evaluation combines controlled arrival patterns with recorded ocean, weather and market arrivals and a completion-order trip workload. We ask:
\begin{enumerate}
\item \textbf{RQ1:} How do insertion depth, chunk size and arrival grouping affect historical insertion cost?
\item \textbf{RQ2:} When do packed, slotted and rotated layouts offer favorable throughput and space tradeoffs?
\item \textbf{RQ3:} How do allocation, splitting and range access alter the local movement advantage inside a database engine?
\end{enumerate}

The contributions are a matched implementation and evaluation; characterization of the suffixes affected by late insertion; and diagnostic accounting of movement, growth, splits, occupancy, process memory and range-query phases. These measurements explain why rotation can relocate fewer bytes while slotted storage writes faster, and why iterator allocation can dominate an apparent range-read advantage. A targeted Linux replay checks the workload contrast on a second configuration.

\section{Chunk layouts}\label{sec:layouts}

\paragraph{Packed arrays.}
An uncompressed sample contains a 64-bit timestamp and a 64-bit value. Packed storage appends a newer sample or inserts an older sample at its sorted position. For a chunk with $n$ samples and a new sample of sorted rank $j$, a historical insertion shifts $n-j$ existing samples. The binary-search control keeps this representation and uses binary timestamp search for historical inserts and for range boundaries. It copies a contiguous run for a range query.

\paragraph{Rotated blocks.}
The rotated layout uses the explicit-pivot, gap-free two-level Rotated Sort construction~\cite{lamwong}. Its organization and operations are defined here. One sample array is divided into consecutive blocks. Block $b$, numbered from zero, starts at offset $s_b=b(b+3)/2$. A full block contains one separator $a_b$ followed by $b+1$ samples in a list $L_b$. The separator is the smallest item in its block. Each block's keys are at most the next block's separator. The samples after the separator form a circularly sorted sequence. An offset $p_b$ identifies the maximum in that sequence, so traversal starts at the next position and wraps once. The non-full growing tail remains in physical order and admits an append fast path. If an exchange rotates a full final block, a new tail is opened immediately; the rotated block is then no longer the active tail. With $n$ live samples there are $O(\sqrt n)$ blocks, the largest of which contains $O(\sqrt n)$ samples.

\begin{figure*}[t]
\centering
\includegraphics[width=.97\linewidth]{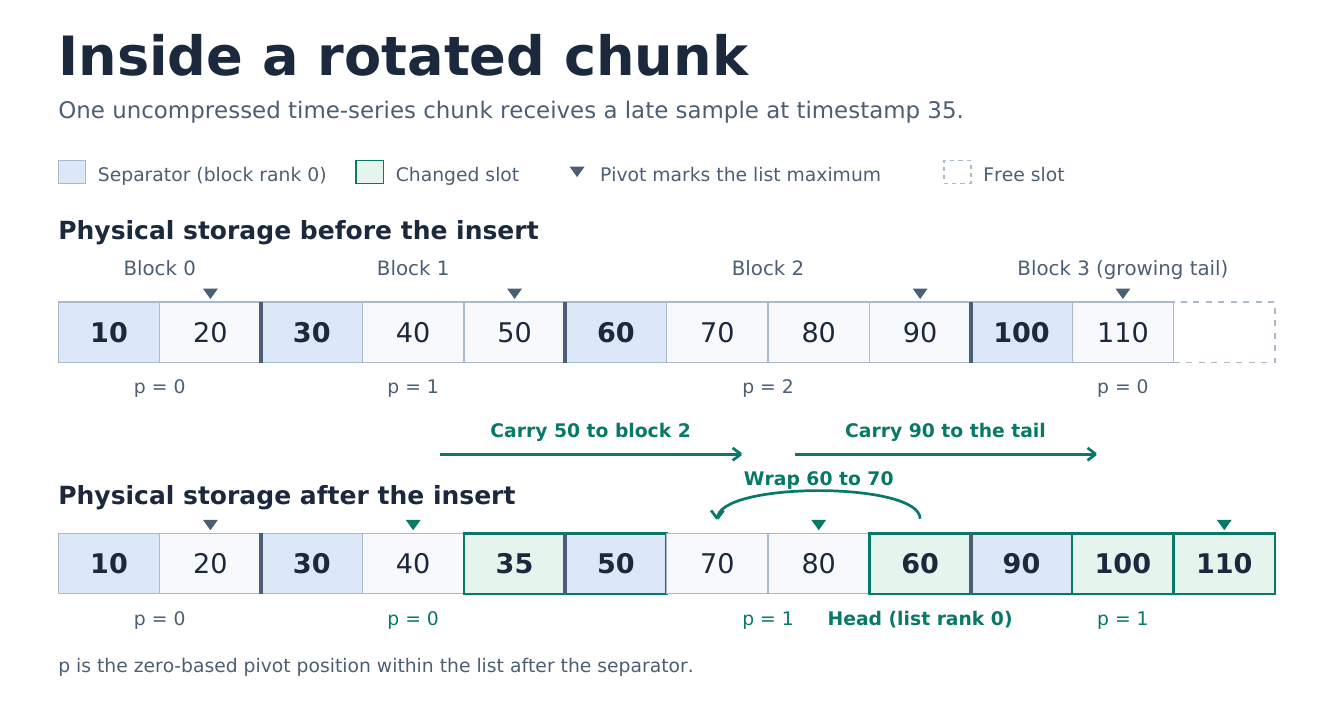}
\caption{Physical storage before and after inserting timestamp 35. The insert carries 50 into block 2 and 90 into the growing tail.}
\label{fig:chunk-layout}
\Description{Physical slots before and after inserting timestamp 35. Separators, changed slots and pivots show the carry into the next block and the growing tail.}
\end{figure*}

A historical insert locates its block by searching the separators. It opens a slot within that block and carries the displaced maximum to the following block. In each intervening full block, the carry replaces the separator, the old separator takes the position of the block maximum, and an offset update makes that position the circular minimum. The displaced maximum becomes the next carry. In Figure~\ref{fig:chunk-layout}, block 2's list becomes $[70,80,60]$ in physical storage. The pivot points to 80, so a read starts at 60 and wraps to 70 and 80.

Algorithm~\ref{alg:rotation-insert} describes the chunk-local insertion. \textsc{ExchangeFull} keeps the smallest $|L_b|$ samples from the list and the input, updates the pivot, and returns the greatest sample. It can use local shifts within the block. \textsc{AppendInOrder} appends at the physical end and either updates the tail pivot or opens a block. When historical insertion reaches a full tail, \textsc{ExchangeFull} sends the final maximum to a new block as its separator. The engine handles allocation, splits, and duplicates.

\begin{algorithm}[htbp]
\small
\caption{Insert a new timestamp into a rotated chunk}
\label{alg:rotation-insert}
\begin{algorithmic}[1]
\Require Sample $x$ with a new timestamp and room for one additional sample
\If{the chunk is empty or $x$ follows its maximum timestamp}
  \State \Call{AppendInOrder}{$x$}
  \State \Return
\EndIf
\State $t\gets$ index of the last occupied block
\State $b\gets$ index of the last separator smaller than $x$, or $0$ if none
\If{$x<a_b$}
  \State $(x,a_b)\gets(a_b,x)$
\EndIf
\If{$b<t$}
  \State $x\gets\Call{ExchangeFull}{L_b,p_b,x}$
  \For{$c=b+1,\ldots,t-1$}
    \State $(x,a_c)\gets(a_c,x)$
    \State $(x,L_c[p_c])\gets(L_c[p_c],x)$
    \State $p_c\gets(p_c-1)\bmod |L_c|$
  \EndFor
  \State $(x,a_t)\gets(a_t,x)$
\EndIf
\If{block $t$ is full}
  \State $x\gets\Call{ExchangeFull}{L_t,p_t,x}$
  \State Start a new tail block with separator $x$ and pivot $0$
\Else
  \State Insert $x$ in physical sorted order into $L_t$
  \State $p_t\gets |L_t|-1$
\EndIf
\end{algorithmic}
\end{algorithm}

\paragraph{Local insertion cost.}\label{sec:local-insertion}
For a nonempty chunk with $B$ occupied blocks, the first $B-1$ blocks are full and the final block contains at least its separator. Hence
\begin{equation}\label{eq:block-count}
 \frac{B(B+1)}{2}\le n\le\frac{B(B+3)}{2},
\end{equation}
because a full block $b$ contains $b+2$ samples. Thus $B=\Theta(\sqrt n)$, and the largest block contains at most $B+1=O(\sqrt n)$ samples. An insertion searches the separators in $O(\log n)$ time, shifts at most a block's worth of samples at each endpoint, and performs constant work in every intervening block because its pivot is stored explicitly. Total local insertion work is therefore $O(\sqrt n)$, using $O(\sqrt n)$ words for pivots. This bound assumes available buffer space. Growth or splitting can each require $O(n)$ additional copying.

To serve a time range, the implementation determines two sorted ranks with binary searches over separators and within the selected blocks. For inclusive timestamp bounds $[\ell,h]$, \textsc{LowerBoundRank} finds the first rank with timestamp at least $\ell$ and \textsc{UpperBoundRank} the first rank with timestamp greater than $h$. Either search returns $n$ when it runs past the last sample. Algorithm~\ref{alg:rotation-range} emits the selected separator and up to two contiguous list spans per block. For example, the range $[60,80]$ in Figure~\ref{fig:chunk-layout} reads 60 at the physical end of block 2, then wraps to read 70 and 80.

\begin{algorithm}[htbp]
\small
\caption{Read a timestamp range in ascending order}
\label{alg:rotation-range}
\begin{algorithmic}[1]
\Require Inclusive timestamp bounds $\ell\le h$
\State $i\gets\Call{LowerBoundRank}{\ell}$
\State $j\gets\Call{UpperBoundRank}{h}$
\While{$i<j$}
  \State $b\gets$ block containing logical rank $i$
  \State $e\gets\min(j,s_{b+1})$
  \If{$i=s_b$}
    \State Emit $a_b$ and advance $i$ by one
  \EndIf
  \If{$i<e$}
    \State $q\gets (p_b+i-s_b)\bmod |L_b|$ \Comment{First physical list offset}
    \State $r\gets\min(e-i,|L_b|-q)$
    \State Emit $L_b[q:q+r]$
    \If{$r<e-i$}
      \State Emit $L_b[0:e-i-r]$ \Comment{Half-open slices}
    \EndIf
  \EndIf
  \State $i\gets e$
\EndWhile
\end{algorithmic}
\end{algorithm}

\paragraph{Local range cost.}\label{sec:local-range}
Each range boundary is found by binary search over the separators and within the selected circular list. With an explicit pivot, a logical list index maps to a physical slot by modular arithmetic, so both boundary searches together take $O(\log(n+1))$ time. Traversal emits the selected separator and at most two contiguous list spans per visited block. Each visited block contributes at least one result, so a nonempty range returning $k$ samples visits at most $k$ blocks and performs $O(k)$ traversal work. Total work is $O(\log(n+1)+k)$; an empty chunk is handled in constant time. The fixed-width implementation computes the block for a rank by inverting $s_b$ and checking neighboring integer boundaries. The access pattern differs from a contiguous packed scan.

\paragraph{Slotted chunks.}
PostgreSQL's page format maintains item identifiers that reference payloads stored elsewhere on the same page. During a B-tree insertion the page can shift the identifiers while the existing payloads stay in their slots~\cite{pgpage,pgcode}. Our C++ baseline models this distinction with an append-allocated sample array and a timestamp-ordered array of 16-bit slot identifiers. Its binary searches dereference the identifiers, historical inserts shift identifiers, and range reads gather samples by following them. It shifts $O(n)$ identifiers in the worst case. Its 2-byte identifiers are sufficient for all tested capacities and give this fixed-width baseline a smaller metadata cost than PostgreSQL's 4-byte item identifiers. The experiment models a chunk layout rather than PostgreSQL's transaction or index machinery.

\section{A depth-sensitive cost model}\label{sec:cost}
The layouts differ in the width and number of relocated items, the metadata they maintain, and how they return ordered ranges. This section connects those mechanisms to measurable work. Logical relocation, elapsed service time and reserved memory are modeled separately.

\subsection{Scope, insertion depth and inversions}
For a new timestamp inserted into layout $L\in\{P,S,R\}$, let $n_i^L$ be the live count of its destination chunk and $j_i^L\in[0,n_i^L]$ its insertion rank. Define
\begin{equation}
 d_i^L=n_i^L-j_i^L.
\end{equation}
Here $P$, $S$ and $R$ denote packed, slotted and rotated storage. Duplicate updates are a separate operation. A write can arrive before the series maximum yet append to its historical destination chunk, giving $d_i^L=0$. Lateness relative to the series tail and depth inside the chunk are therefore different quantities.

In one unsplit array of distinct keys, the sum of insertion depths from an initially empty array equals the inversion count: each earlier key larger than the arriving key contributes once. In a collection of chunks, larger keys in other chunks do not belong to the shifted suffix. Chunk-local depth therefore measures the part of this ordering work performed inside the destination chunk.

The common packed-reference depths in Table~\ref{tab:depth} characterize the workload. Actual movement counters must use each layout's own chunk boundaries and occupancy. In particular, substituting $d_i^P$ for $d_i^S$ would ignore differences caused by slot metadata and splitting.

\subsection{Logical relocation within a chunk}
Let $s=16$ bytes be the sample width and $h=2$ bytes the identifier width. We count destination bytes written while relocating \emph{pre-existing} samples or identifiers to different array positions. The new sample and new identifier stores, pivot updates, temporary register copies, resizing and split copies are accounted for separately. This convention measures logical movement, not reads plus writes or memory-bus traffic.

Without growth or splitting, packed and slotted suffix relocation is
\begin{equation}\label{eq:packed-slotted-movement}
 M_i^P=s d_i^P, \qquad M_i^S=h d_i^S.
\end{equation}
At equal depth, shifting 2-byte identifiers writes one eighth of the destination bytes of shifting 16-byte samples. This is not an eightfold time guarantee: lookup, the incoming record store, indirection and cache behavior also contribute.

For a non-append insertion into a nonempty rotated chunk, let $b_i$ and $t_i$ be the landing and final block indices before insertion. Let $\mathcal I_i$ contain the intervening full blocks, and $a_i=|\mathcal I_i|=\max(0,t_i-b_i-1)$. Let $e_i$ count endpoint relocations, including separator changes and an old record placed in a newly opened tail. Count the endpoint only once if $b_i=t_i$. At intermediate block $c$, let $r_{ic}$ count writes that relocate existing samples under Algorithm~\ref{alg:rotation-insert}. Then
\begin{equation}\label{eq:rotation-movement}
 M_i^R=s\left(e_i+\sum_{c\in\mathcal I_i}r_{ic}\right)
       \ \le\ s(e_i+2a_i), \qquad r_{ic}\in\{1,2\}.
\end{equation}
Each intermediate block writes two payload positions, but the incoming sample can pass unchanged through the landing block and become the next separator. In that case one of those writes installs the new sample rather than relocating an old one. Thus $s(e_i+2a_i)$ is an upper bound under this convention, not an exact count in every case. Concrete helpers may introduce further copy instructions; instrumentation must document whether it counts logical relocations or executed copies.

Equation~\ref{eq:block-count} bounds the number of blocks and both endpoint sizes by $O(\sqrt{n_i^R})$. The linear local exchanges in Algorithm~\ref{alg:rotation-insert} therefore give $M_i^R=O(s\sqrt{n_i^R})$. Actual movement depends on the landing block and local insertion position. The append path has no existing-sample relocation. A resize or split can still move $O(n_i^L)$ samples.

For new timestamps, with a late-write fraction $p$ and non-late writes appending, the packed expectation is
\begin{equation}\label{eq:mean-depth}
 \mathbb E[M^P]=s\,p\,\mathbb E[d^P\mid\text{late}].
\end{equation}
When $p=0$, movement is zero and the conditional mean need not be defined. The mean and total depth determine this accounting; median and p95 alone do not. A minority of deep insertions can contribute much of the movement. Burst grouping can change cache reuse and chunk state even if aggregate lateness statistics remain similar.

\subsection{Range access}
All three layouts can locate the range boundaries in $O(\log(n+1))$ time and emit $k$ results in $O(k)$ work. Section~\ref{sec:local-range} explains this for rotation. Their physical access differs: packed storage scans a contiguous span, slotted storage gathers records through identifiers, and rotation emits a separator and at most two list spans per visited block.

For the same logical range, a first-order model of chunk-local read work is
\begin{align}\label{eq:reads}
 Q_P(n,k)&=\alpha_P\log(n+1)+\beta_P k+\delta_P,\notag\\
 Q_S(n,k)&=\alpha_S\log(n+1)+\beta_S k+\delta_S,\\
 Q_R(n,k,v)&=\alpha_R\log(n+1)+\beta_R k+\gamma_R v+\delta_R,\notag
\end{align}
where $v$ is the number of rotated blocks visited. The coefficients represent effective lookup, emission and access-locality costs; no ordering of their values is assumed. The block term accounts for visiting separators and setting up spans. For multi-chunk ranges, sum local costs over the chunks visited and include engine routing and reply costs separately. Equal timestamp windows can return different numbers of records across workloads, so $k$, visited chunk count and range service time must be reported. Section~\ref{sec:range-diagnostics} separates the Citi Bike iterator allocation cost from chunk-local lookup and materialization.

\subsection{Reserved space and occupancy}
The storage totals below are in bytes. Let $C_L$ count reserved sample slots, $R_{\mathrm{cap}}$ count reserved directory entries, $\omega$ be bytes per directory entry, and $K_L$ be fixed header bytes per chunk. For ideal payload and identifier arrays,
\begin{align}\label{eq:space}
 B_P&=sC_P+K_P,\notag\\
 B_S&=(s+h)C_S+K_S,\\
 B_R&=sC_R+\omega R_{\mathrm{cap}}+K_R,\notag
\end{align}
with $R_{\mathrm{cap}}=O(\sqrt{C_R})$ when the directory is sized for the reserved sample capacity. Slotted payload and identifier reservations are assumed to have the same capacity in this idealized expression; actual reservations should be measured separately. The directory has one pivot entry per reserved block. Equation~\ref{eq:block-count} therefore gives $O(\sqrt C)$ machine words; representing offsets in $O(\log C)$ bits gives an $O(\sqrt C\log C)$-bit bound.

Ignoring headers and rounding, equal byte budgets give an approximate slotted-to-packed capacity ratio of $s/(s+h)=8/9$. This does not fix a series-memory or process-memory ratio. Summing reserved storage over chunks must account for occupancy, spare capacity, allocator rounding and directory reservations. Different chunk histories can produce different split counts during the timed interval; lower nominal capacity alone does not imply more splits in that interval. The \command{TS.INFO} estimates are per-series allocation estimates. Section~\ref{sec:write-diagnostics} additionally reports final process RSS relative to an empty-server baseline; neither quantity measures peak memory or decomposes allocator overhead.

\subsection{Service cost, crossover conditions and validation}
For a workload with $q$ range queries per write, consider the mean service work per write-and-query cycle:
\begin{equation}\label{eq:service}
 \overline T_L=\overline H_L+\overline S_L
       +\lambda_L\mathbb E[M^L]+\overline U_L
       +\overline G_L+\overline F_L+q\mathbb E[Q_L].
\end{equation}
Here $H_L$ covers command, routing, reply and iterator scratch-buffer allocation work for the full write-and-query cycle; its mean depends on the workload and the allocation policy. $S_L$ covers write lookup, $U_L$ incoming-item stores and write metadata/control, $G_L$ backing-buffer growth, and $F_L$ splitting. The read term $Q_L$ covers chunk-local lookup and traversal. These terms exclude relocation already counted in $\lambda_L M^L$ and read traversal counted in $Q_L$. A copy performed as part of a split must not be counted again as a separate growth copy. The effective movement coefficient $\lambda_L$ can differ across layouts and platforms; a constant coefficient is only a first-order approximation to size- and cache-dependent copying costs.

Let $A_L=\overline H_L+\overline S_L+\overline U_L+\overline G_L+\overline F_L$. Rotation has lower modeled service cost than packed storage when
\begin{equation}\label{eq:crossover}
 \lambda_P s\mathbb E[d^P]-\lambda_R\mathbb E[M^R]
 > (A_R-A_P)+q\bigl(\mathbb E[Q_R]-\mathbb E[Q_P]\bigr).
\end{equation}
Replacing every $P$-indexed quantity by its $S$ counterpart gives the comparison with slotted storage, whose movement term is $\lambda_S h\mathbb E[d^S]$. These inequalities express the tradeoff; they are not calibrated crossover predictions. Short suffixes offer little movement to save, while range traversal, growth and splits can offset a write advantage. Pipelined client throughput also depends on client execution, transport and scheduling, so its inverse should not be identified directly with Equation~\ref{eq:service}.

\paragraph{Empirical use.}
Section~\ref{sec:bytes-moved} measures logical relocation for controlled inserts. Section~\ref{sec:write-diagnostics} extends the accounting to complete replays, separating ordinary insertion, growth and split copies and reporting occupancy and process RSS. Section~\ref{sec:range-diagnostics} measures query phases and changes scratch allocation while preserving each layout's replies and chunk boundaries. These experiments explain observed costs; they do not fit portable timing coefficients or establish predictive crossover thresholds. Main throughput results use the timing builds, while diagnostic phase measurements and the scratch-allocation intervention use separate instrumented builds.

\section{Redis integration}\label{sec:integration}
The prototype extends the existing uncompressed chunk interface in Redis 8.10.1 with RedisTimeSeries v8.10.0~\cite{redispins}. It uses the server's existing routing, \command{TS.ADD}, and \command{TS.RANGE} command paths. The chunk implementation provides an append path, historical upserts, and ordered forward and reverse scans. On a split it normalizes the original buffer and constructs two rotated chunks. A C bridge exposes the C++ sample array and rotation offsets to the engine.

Growth after a full chunk is a separate cost from creating space within a block. The first implementation called \command{reserve} for one extra sample on each full-chunk backfill. This reallocated the sample array and copied its contents. The revised implementation reserves up to 64 slots in a batch and accounts for physical reservation independently from the logical chunk size. Specifically, a reserve request adds $\min(64,\max(1,\lfloor C/32\rfloor))$ slots at logical capacity $C$. Logical size advances one sample at a time for Redis's existing split check. This is a bounded-buffer optimization for the tested chunk sizes. Allocation and split can still produce individual linear-time operations.

\ifdefined\extendedversion
\subsection{Worked example across chunks}
Figure~\ref{fig:chunk-operations} illustrates the chunk collection and the blocks within a chunk, using a nine-sample chunk capacity and a conceptual zero-based rank lookup. The drawn cumulative counts explain how a global rank could be resolved to a local one; the evaluated Redis commands route by timestamp and do not evaluate a global-rank API. The first late insert still fits in B, while the next exceeds the capacity and triggers a split.

\begin{figure}[H]
\centering
\includegraphics[width=.97\linewidth]{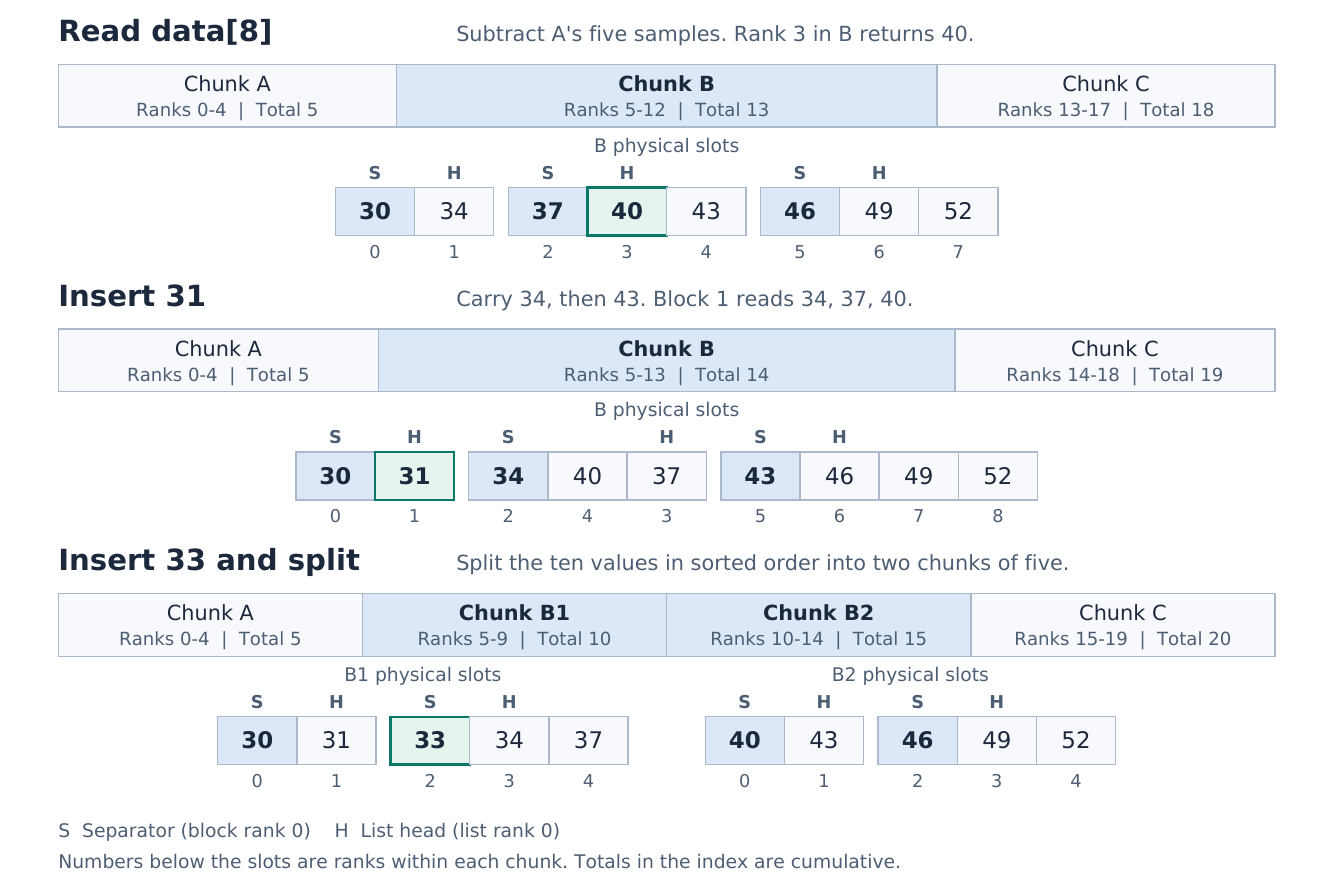}
\caption{A rank lookup, a late insert, and a split in the same sequence. The index shows global ranks. The expanded chunks show physical slots, with the selected or inserted value highlighted in each panel.}
\label{fig:chunk-operations}
\Description{A conceptual rank lookup, historical insertion and split across a collection of chunks. Expanded physical slots show displaced samples, circular-list pivots and the two successor chunks.}
\end{figure}

When 31 is inserted, 34 moves from block 0 to the separator slot of block 1. The old separator, 37, takes the slot vacated by 43. The pivot moves from 43 to 40, making 37 the head of the circular list. When 33 is inserted, B splits into two chunks built from consecutive ranges of the sorted data. The cumulative counts change from $(5,14,19)$ to $(5,10,15,20)$.

\else
A conceptual example of rank lookup, insertion and splitting is retained in Supplementary Section~C. The evaluated Redis commands route by timestamp; they do not implement a global-rank API.
\fi

\section{Evaluation methodology}\label{sec:method}
Except for the Linux validation in Section~\ref{sec:linux}, measurements use a 14-inch MacBook Pro (2023, Mac14,9) with an Apple M2 Pro (arm64; six performance and four efficiency cores), 32 GB unified memory, and macOS 26.7.3 (25G342). Native C++ tests use Apple Clang 21.0.0 (clang-2100.3.34.2), C++20 and \command{-O3 -DNDEBUG}. Redis uses a private local Unix socket with persistence disabled. Prefill and verification are outside timing.

\paragraph{Fixed-budget chunk replay.}
We compare binary-search packed, slotted, and rotated chunks at 4, 64, and 256 KiB of payload plus layout metadata. These budgets exclude fixed container headers, allocator rounding, and the caller's query output buffers. The slotted layout reserves 18 bytes per possible sample. For each size, all layouts start at half of the packed slot capacity and end at 95\% of the slotted capacity, rounded down, so every replay fits every layout. At 64 KiB the trace grows from 2,048 to 3,458 samples. A randomly selected count of writes receives distinct historical timestamps drawn uniformly from before the current tail. The benchmark tests 0--100\% historical writes, selectively interleaved with range reads of 32 or 128 nominal sample intervals. Query starts are sampled from the end-of-trace timestamp interval. Each point has seven trials. Each trial repeats the trace to time at least 131,072 writes per layout. The benchmark checks the exact final contents and range checksums on every trial and compares each returned range with the packed reference in a separate correctness replay.

\paragraph{Multi-chunk Redis stress test.}
The native \command{redis-benchmark} client sends 100,000 \command{TS.ADD} requests with uniformly drawn timestamps to one initially empty series, using 50 clients and a pipeline depth of one. Almost all requests are out of order after the initial records. Every layout retains 99,951 distinct samples and finishes at 33 chunks with a configured chunk target of 64 KiB. We use eight paired trials in rotating layout order and verify that all layouts return the exact same timestamps and expected values. Measurements include client throughput and p99 write latency, Redis's mean execution time, and the series memory estimate from \command{TS.INFO}.

\paragraph{Mixed multi-chunk replay.}
Four series each start with 12,288 in-order samples and receive 4,096 timed writes, with up to 128 commands per pipeline. The replay chooses a fixed historical share and draws late timestamps uniformly from before the current tail. The sample range queried starts within the prefill interval. We test writes alone, one short range per ten writes, and one wider range per write, using the same nominal window widths as the native benchmark. Each point has six paired trials spanning three synthetic traces. The reported gain is the median of per-trial throughput ratios against the binary-search packed control. Every run checks command and sample counts and compares the exact sorted contents of a representative series with its reference trace.

\paragraph{Matched multi-layout replay.}
Packed, rotated and slotted chunks use the same Redis adapter and batched growth rule. Their configured 4, 64 or 256 KiB targets include layout metadata. Stock uncompressed Redis provides the built-in reference. Selected runs also use stock compressed Redis, with 4 KiB corresponding to its default chunk target. We test two identical series, rotate the order of the layouts across trials, and check command counts and the complete final contents of both series. End-to-end throughput counts all timed commands. Reported memory is the median of the two final per-series estimates from \command{TS.INFO}. Paired gains are medians of trial-by-trial throughput ratios.

\paragraph{Controlled arrivals and insertion depth.}
The matched synthetic sweep spans 64 and 256 KiB, 10\% and 50\% late writes, near delays of 1--64 nominal sample intervals, deep delays of 4,096--8,192 intervals, and scattered late writes or 64-write bursts. The two schedules are writes alone and one short range read per ten writes. The recorded-trace analysis measures the suffix that packed storage would shift inside the destination chunk, accounting for routing and the split threshold. It reports the median and p95 across late writes. The same percentage of late writes can hide substantially different suffix lengths.

\paragraph{Recorded arrivals and trip completions.}
Ocean I and Ocean II use the first 65,536 observations of two different Ocean Observatories Initiative coastal glider recoveries, G0871 and G1135, with recorded repository ingestion time and measured depth~\cite{ooi}. NOAA MADIS METAR combines stations into one time series and orders reports by receipt minute~\cite{madis}. We replay both archive order and ascending observation time within minute ties. A sensitivity run uses recorded air temperatures and a companion run uses ordinal values on those same observations. The Tardis market profiles use one full day each from Binance Futures, BitMEX and OKX~\cite{tardis}. The Binance replay preserves exchange timestamps, collector receipt order and trade prices. The Citi Bike replay uses 65,536 trips from the June 2026 Jersey City area archive and uses trip completion as an arrival proxy, with trip start as event time and duration as the value~\cite{citi}. These runs use six or twelve paired trials as specified in \recordedresults. In the mixed schedule, reads span one second for Binance, one minute for NOAA and two minutes for Ocean and Citi Bike. The query starts lie within the prefill interval. Timestamp ties use distinct Redis timestamps while preserving event-time order across buckets.

\paragraph{Write diagnostics.}
Separate instrumented builds replay the two ocean recoveries, Citi Bike, and synthetic near and deep arrivals at 50\% late, using 64 and 256 KiB targets and three paired trials per case. Each run starts a fresh Redis process; counters cover the timed writes to both series. Ordinary movement counts relocated existing sample or slot bytes, excluding new-item stores. Growth and split copies are recorded separately, including logical normalization writes during rotated splits. Depth is measured in the actual destination chunk after any split; occupancy is live samples divided by reserved slots immediately before insertion. Depth summaries condition on historical writes, whereas movement and occupancy average all writes. We report medians of trial-level means or counts. Process memory is final RSS minus the empty-server reading before prefill; it covers both series and is distinct from the per-series \command{TS.INFO} estimate.

\paragraph{Range diagnostics.}
Citi Bike controls use six paired trials with the original mixed schedule, read-only queries over its final state, and sorted snapshots with identical chunk boundaries. The matched snapshots adjust byte capacities to give each layout the same sample-slot capacity. Uninstrumented builds provide timing comparisons; separate builds record chunks visited, rows returned, lookup, materialization, and scratch-buffer growth. A 256 KiB control retains each layout's mixed sequence and boundaries but requests space for 24,576 samples at the first scratch resize. Boundary and reply hashes verify the controlled comparisons. Query costs are per-trial per-call means, aggregated by their median; requested scratch bytes sum both temporary arrays across resizes. These diagnostic timings are kept separate from the original uninstrumented throughput results.

\section{Results}\label{sec:results}

\subsection{Growth determines whether the chunk win reaches Redis}
\begin{table}[tbp]
\centering\small
\caption{Multi-chunk Redis backfill stress test at a 64 KiB chunk target. Throughput and mean server time are medians of eight trials.}
\label{tab:growth}
\begin{tabular}{lrr}
\toprule
Layout & Writes/s & Server $\mu$s/write \\
       & \footnotesize Higher is better & \footnotesize Lower is better \\
\midrule
Stock uncompressed (Redis) & 233,375 & 2.30 \\
Packed, binary search & 267,380 & 1.72 \\
Rotated, one-slot growth & 128,953 & 5.76 \\
Rotated, batched growth & \textbf{309,624} & \textbf{1.29} \\
\bottomrule
\end{tabular}
\end{table}

Table~\ref{tab:growth} shows that batched rotation delivers 16\% more throughput than the binary-search packed control and 33\% more than stock uncompressed Redis, winning all eight runs against both. Throughput is 2.4 times that of one-slot rotation. One-slot and batched runs report 1,688,392 and 1,702,280 bytes of series memory, respectively, a 0.82\% increase. Section~\ref{sec:write-diagnostics} separately measures process memory for matched replays.

The same stress test also reports lower tail latency. The median p99 across runs was 0.231 ms for batched rotation, compared with 0.567 ms for one-slot growth and 0.471 ms for the binary-search packed array.

\ifdefined\extendedversion
\subsection{Individual stress trials and arrival-share sensitivity}
\begin{figure}[H]
\centering
\pgfplotsset{stress axis/.style={paper axis,width=.94\linewidth,height=2.3in,xmajorgrids=false,
  xmin=.5,xmax=4.5,xtick={1,2,3,4},xticklabels={Stock (Redis),Binary,One-slot,Batched}}}
\begin{minipage}[t]{.49\textwidth}\centering
\begin{tikzpicture}
\begin{axis}[stress axis,title={Write throughput},ylabel={Thousands of writes/s},ymin=0,ymax=350,
  ytick={0,100,200,300}]
\addplot[only marks,mark=*,mark size=1.45pt,packedblue!76] table[x=x,y=rate]{\StressTrials};
\addplot[only marks,mark=-,mark size=5pt,mark options={solid,line width=1.45pt},rotation]
  table[x=x,y=rate]{\StressMedians};
\end{axis}
\end{tikzpicture}
\end{minipage}\hfill
\begin{minipage}[t]{.49\textwidth}\centering
\begin{tikzpicture}
\begin{axis}[stress axis,title={Write tail latency},ylabel={Client p99 (ms)},ymin=0,ymax=.75,
  ytick={0,.2,.4,.6}]
\addplot[only marks,mark=*,mark size=1.45pt,packedblue!76] table[x=x,y=tail]{\StressTrials};
\addplot[only marks,mark=-,mark size=5pt,mark options={solid,line width=1.45pt},rotation]
  table[x=x,y=tail]{\StressMedians};
\end{axis}
\end{tikzpicture}
\end{minipage}
\caption{Individual trials from the 64 KiB multi-chunk stress test. Each dot is one trial and each horizontal bar is the median. The latency panel plots the 99th percentile reported by \command{redis-benchmark} for each trial.}
\label{fig:growth-trials}
\Description{Individual write-throughput and client p99-latency measurements for stock Redis, a binary-search control, one-slot growth and batched growth. Horizontal marks show medians.}
\end{figure}
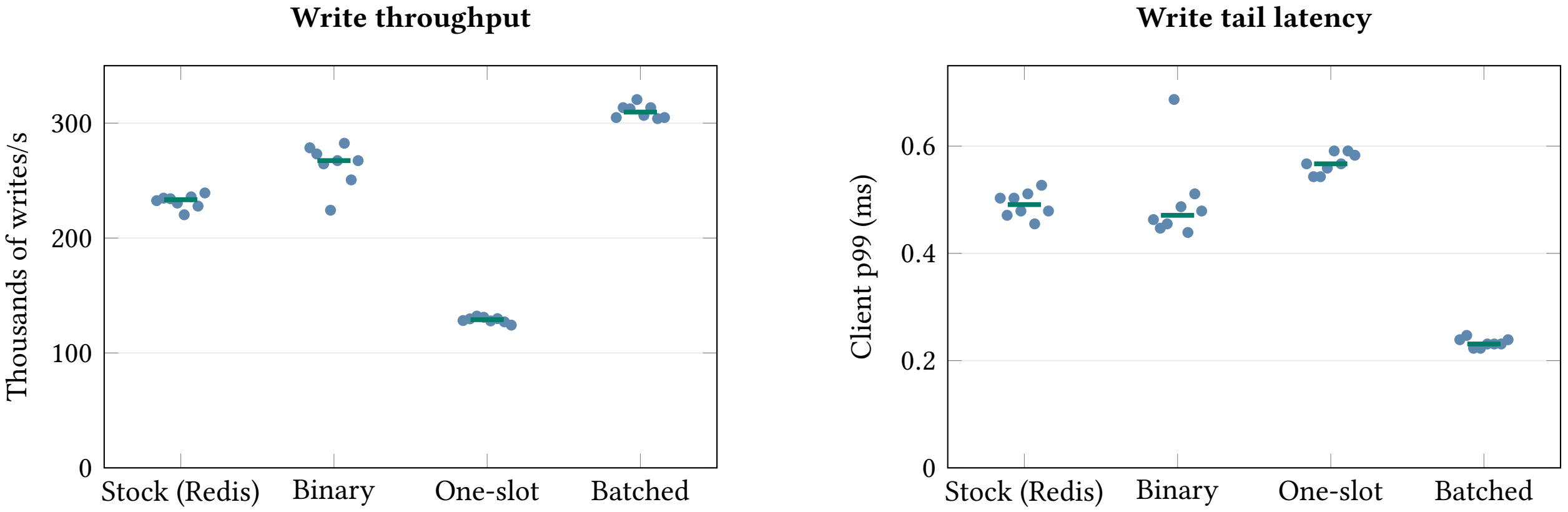
\subsection{Late-arrival share and range reads}
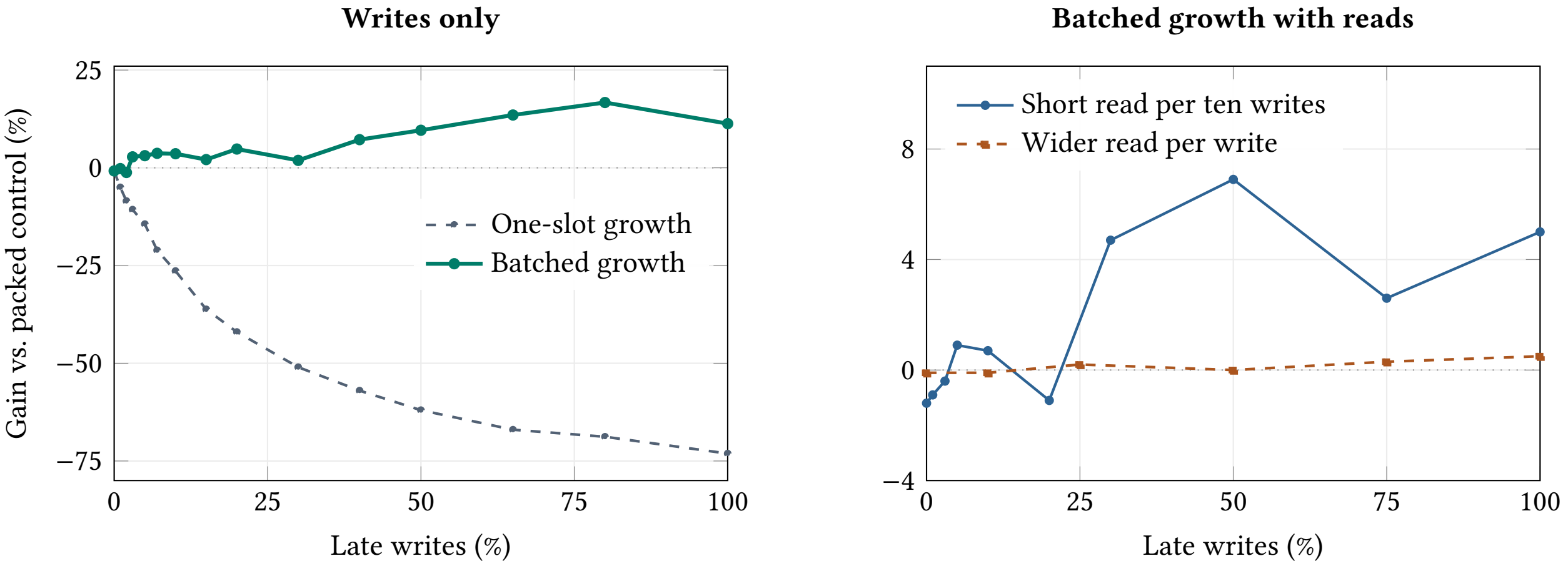
\begin{figure}[H]
\centering
\pgfplotsset{backfill axis/.style={paper axis,width=.94\linewidth,height=2.35in,
  xlabel={Late writes (\%)},xmin=0,xmax=100,xtick={0,25,50,75,100}}}
\begin{minipage}[t]{.49\textwidth}\centering
\begin{tikzpicture}
\begin{axis}[backfill axis,title={Writes only},ylabel={Gain vs.\ packed control (\%)},ymin=-80,ymax=26,
  ytick={-75,-50,-25,0,25},legend style={at={(0.97,0.57)},anchor=east}]
\addplot[black!40,dotted,forget plot] coordinates {(0,0) (100,0)};
\addplot[original,thick,dashed,mark=*,mark size=.75pt] coordinates {
 (0,-0.9) (1,-5.0) (2,-8.5) (3,-10.7) (5,-14.4) (7,-21.1) (10,-26.4) (15,-36.2)
 (20,-42.0) (30,-51.0) (40,-57.0) (50,-62.0) (65,-67.0) (80,-68.8) (100,-73.1)};
\addlegendentry{One-slot growth}
\addplot[rotation,very thick,mark=*,mark size=1.1pt] coordinates {
 (0,-0.8) (1,-0.2) (2,-1.2) (3,2.8) (5,3.1) (7,3.7) (10,3.6) (15,2.1)
 (20,4.8) (30,1.9) (40,7.2) (50,9.6) (65,13.5) (80,16.7) (100,11.3)};
\addlegendentry{Batched growth}
\end{axis}
\end{tikzpicture}
\end{minipage}\hfill
\begin{minipage}[t]{.49\textwidth}\centering
\begin{tikzpicture}
\begin{axis}[backfill axis,title={Batched growth with reads},ymin=-4,ymax=11,
  ytick={-4,0,4,8},legend pos=north west]
\addplot[black!40,dotted,forget plot] coordinates {(0,0) (100,0)};
\addplot[packedblue,thick,mark=*,mark size=1pt] coordinates {
 (0,-1.2) (1,-0.9) (3,-0.4) (5,0.9) (10,0.7) (20,-1.1) (30,4.7) (50,6.9) (75,2.6) (100,5.0)};
\addlegendentry{Short read per ten writes}
\addplot[readorange,thick,dashed,mark=square*,mark size=1pt] coordinates {
 (0,-0.1) (10,-0.1) (25,0.2) (50,0.0) (75,0.3) (100,0.5)};
\addlegendentry{Wider read per write}
\end{axis}
\end{tikzpicture}
\end{minipage}
\caption{Median paired end-to-end throughput gain over a binary-search control based on Redis's uncompressed packed chunk in the 64 KiB multi-chunk replay. Positive values favor rotation. The panels use different vertical scales. Each point summarizes six paired trials across three traces.}
\label{fig:sweep}
\Description{Throughput gains over the packed control across late-arrival shares, comparing one-slot and batched growth for writes alone and two range-read schedules with batched growth.}
\end{figure}

Figure~\ref{fig:sweep} shows the effect of the same allocation change across the arrival sweep. On writes alone at 50\% late arrivals, the one-slot layout delivers 62\% lower throughput than the binary-search control, while the batched layout delivers 9.6\% higher throughput. Batched rotation's median first exceeds the control at 3\% late arrivals, with mixed outcomes across trials at several intermediate rates. It wins all six trials at each tested rate from 40\% through 100\%. This range describes the synthetic distribution and chunk occupancy of the experiment.

Adding one short range per ten writes reduces the gain and increases its variability. At 50\% late arrivals the median gain is 6.9\%. With one wider range per write, batched rotation stays within 0.5 percentage points of the packed throughput across the sampled rates. Wide replies spend more time on the server and client paths outside the chunk update. This result is compatible with a layout-specific read cost inside an isolated chunk.

\else
Supplementary Section~D retains the individual stress trials and the earlier late-arrival-share sweep, including its range-read schedules.
\fi
The following matched comparisons vary insertion depth and layout under a common allocation policy.

\subsection{Small offsets are a stronger control}
\begin{table*}[t]
\centering\small
\caption{Selected fixed-budget chunk results. Values are median nanoseconds per write including scheduled reads. Lower values are better.}
\label{tab:slotted}
\begin{tabular}{rrlrrr}
\toprule
Budget (KiB) & Late (\%) & Read schedule & Packed & Slotted & Rotated \\
\midrule
4 & 10 & Writes only & \textbf{4.72} & 5.61 & 6.68 \\
64 & 10 & Writes only & 31.00 & \textbf{12.45} & 12.99 \\
64 & 100 & Writes only & 302.82 & \textbf{93.84} & 118.80 \\
64 & 10 & Wider read per write & \textbf{137.82} & 157.45 & 219.70 \\
256 & 10 & Writes only & 126.69 & 26.81 & \textbf{20.93} \\
256 & 100 & Writes only & 1,286.03 & 222.06 & \textbf{178.72} \\
256 & 100 & Short read per ten writes & 1,295.36 & 236.03 & \textbf{198.55} \\
256 & 100 & Wider read per write & 1,489.79 & \textbf{436.86} & 462.42 \\
\bottomrule
\end{tabular}
\end{table*}

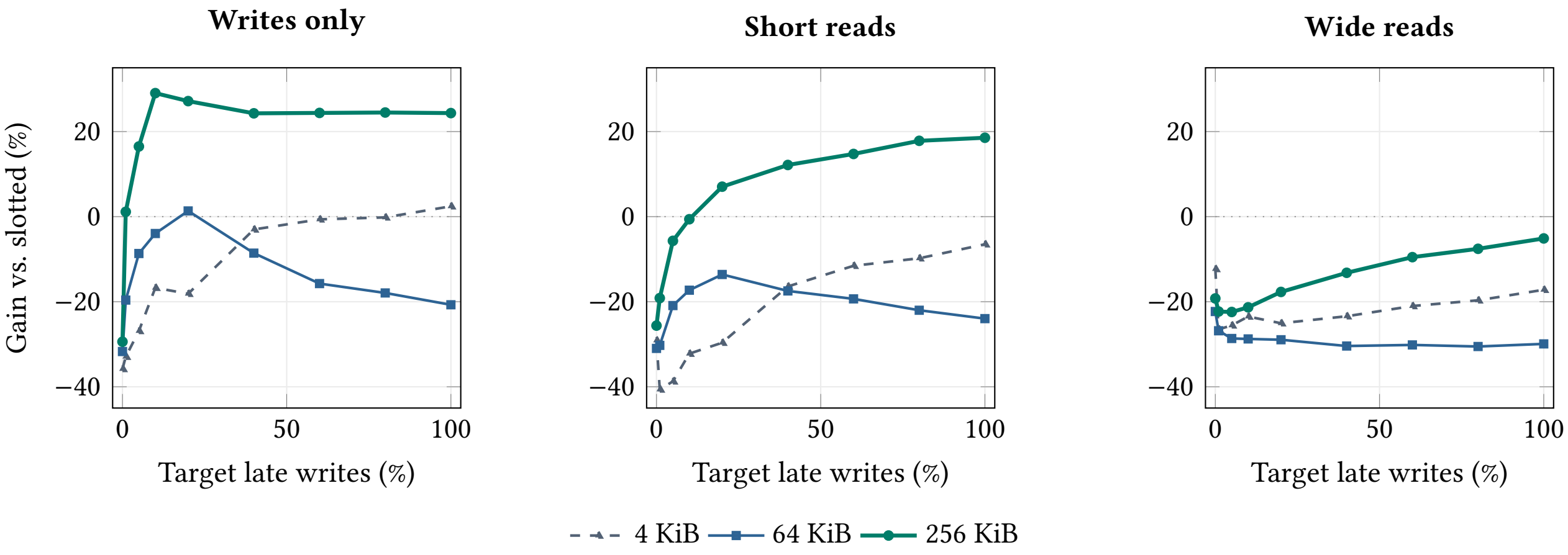
\begin{figure*}[t]
\centering
\pgfplotsset{slotted axis/.style={paper axis,width=.94\linewidth,height=2.05in,
  xmin=-3,xmax=103,xtick={0,50,100},ymin=-45,ymax=35,ytick={-40,-20,0,20},
  xlabel={Target late writes (\%)}}}
\begin{minipage}[t]{.321\textwidth}\centering
\begin{tikzpicture}
\begin{axis}[slotted axis,title={Writes only},ylabel={Gain vs.\ slotted (\%)},
  legend to name=slotSizes,legend columns=3]
\addplot[black!40,dotted,forget plot] coordinates {(0,0) (100,0)};
\plotslotted{\SlotsWrites}
\legend{4 KiB,64 KiB,256 KiB}
\end{axis}
\end{tikzpicture}
\end{minipage}\hfill
\begin{minipage}[t]{.321\textwidth}\centering
\begin{tikzpicture}
\begin{axis}[slotted axis,title={Short reads}]
\addplot[black!40,dotted,forget plot] coordinates {(0,0) (100,0)};
\plotslotted{\SlotsShort}
\end{axis}
\end{tikzpicture}
\end{minipage}\hfill
\begin{minipage}[t]{.321\textwidth}\centering
\begin{tikzpicture}
\begin{axis}[slotted axis,title={Wide reads}]
\addplot[black!40,dotted,forget plot] coordinates {(0,0) (100,0)};
\plotslotted{\SlotsWide}
\end{axis}
\end{tikzpicture}
\end{minipage}
\par\smallskip
\pgfplotslegendfromname{slotSizes}
\caption{Rotation versus 16-bit slotted storage in the isolated chunk benchmark. Points are median paired throughput gains across seven trials. A positive gain favors rotation. The short-read workload issues one range per ten writes and the wide-read workload issues one per write.}
\label{fig:slotted-sweep}
\Description{Three panels compare rotation with compact slotted storage for writes alone, short reads and wide reads at three byte budgets.}
\end{figure*}

Table~\ref{tab:slotted} and Figure~\ref{fig:slotted-sweep} show the cost of moving samples versus moving small identifiers. At 64 KiB, writes alone approach parity around 10--20\% late before the slotted layout builds a lead as more writes arrive late. At 100\% late writes, it takes 93.84 ns per write versus 118.80 ns for rotation. Accounting for identifiers reduces the slotted chunk's capacity to 3,640 samples, about 10\% below the rotated chunk's 4,051 slots. Both replay the same sample sequence within the same byte budget. The full-replay diagnostics in Section~\ref{sec:write-diagnostics} measure occupancy and splitting separately for each layout.

At 256 KiB, rotation beats the slotted layout in all seven write-only trials at every tested rate from 5\% late upward. Median paired throughput gains are 29\% at 10\% late and 24\% at 100\% late. One short read per ten writes delays the consistent lead to 20\% late in this test. With a wider range per write, the slotted layout is faster than rotation at every sampled rate at 256 KiB. At 4 KiB, packed storage provides the best median across the sampled wide-read cases. These results make both the chunk budget and the read schedule important when evaluating rotation against a compact index of offsets.

\subsection{Bytes moved at controlled insertion depths}\label{sec:bytes-moved}
We call the instrumented C++ chunk adapter directly to measure logical relocation $M^L$ in Equation~\ref{eq:service}. Each probe starts with a fresh 64 or 256 KiB chunk and preloads the same 3,072 or 12,288 distinct samples in each layout, respectively. The two prefill histories insert in timestamp order or insert every other timestamp first and then fill the gaps. The probe inserts one new timestamp at a specified rank, so its depth is the same in all three layouts. Depth zero uses the append path. The sweep covers 269 depths at 64 KiB and 271 at 256 KiB, including the two endpoints, for 3,240 probes across all layouts and histories. Packed and slotted counters multiply the measured suffix length by the sample and identifier widths, respectively. For rotation, the adapter counts sample placement destinations along the insertion path and subtracts the placement of the new sample. We verify the full ordered timestamps and values against the reference sequence after each probe and confirm zero allocations for growth and zero splits during the measured insert.

\begin{figure*}[t]
\centering
\begin{tikzpicture}
\begin{groupplot}[
  paper axis,
  group style={group size=2 by 1,horizontal sep=22pt},
  width=.375\linewidth,height=1.72in,scale only axis,
  xmode=log,ymode=log,log basis x=2,log basis y=2,
  xmin=1,xmax=20500,ymin=1,ymax=300000,
  xtick={1,16,256,4096,16384},xticklabels={1,16,256,{4,096},{16,384}},
  ytick={2,32,512,8192,131072},yticklabels={2,32,512,{8,192},{131,072}},
  every axis plot/.append style={no marks,thick,line join=round}]
\nextgroupplot[title={64 KiB (3,072 existing samples)},ylabel={Logical bytes moved}]
\addplot[packedblue] table[x=depth,y=packed]{figures/chunk-bytes-moved-64.dat};
\addplot[readorange,dashed] table[x=depth,y=slotted]{figures/chunk-bytes-moved-64.dat};
\addplot[rotation,very thick] table[x=depth,y=rotated]{figures/chunk-bytes-moved-64.dat};
\nextgroupplot[title={256 KiB (12,288 existing samples)},yticklabels=\empty,
  legend to name=bytesMovedLegend,legend columns=3]
\addplot[packedblue] table[x=depth,y=packed]{figures/chunk-bytes-moved-256.dat};
\addlegendentry{Packed}
\addplot[readorange,dashed] table[x=depth,y=slotted]{figures/chunk-bytes-moved-256.dat};
\addlegendentry{Slotted}
\addplot[rotation,very thick] table[x=depth,y=rotated]{figures/chunk-bytes-moved-256.dat};
\addlegendentry{Rotated}
\end{groupplot}
\end{tikzpicture}\par
\small Insertion depth (existing samples after the inserted timestamp)\par
\pgfplotslegendfromname{bytesMovedLegend}
\caption{Logical bytes moved by one historical insert into a preallocated chunk. Both axes use logarithmic scales. Each curve represents both prefill histories, which produced the same counts. Depth zero is the append control, which relocates zero bytes.}
\label{fig:bytes-moved}
\Description{Logarithmic plots compare logical bytes relocated at each insertion depth. Packed and slotted movement grows linearly with depth; rotation has changes at block boundaries.}
\end{figure*}
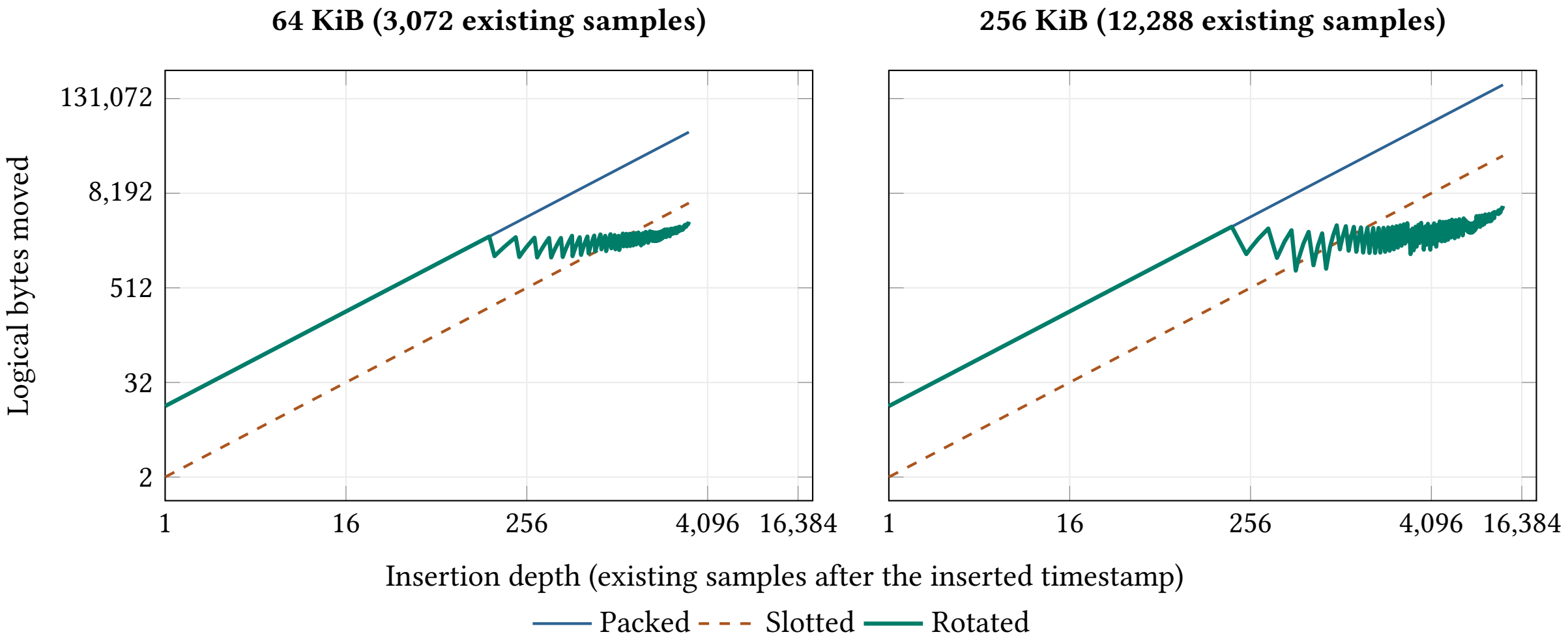

Figure~\ref{fig:bytes-moved} shows how logical relocation changes as the insertion point moves away from the tail. Packed and slotted relocation grow with depth according to Equation~\ref{eq:packed-slotted-movement}. Rotation also shifts samples for shallow inserts within the final block. At depth 32, packed and rotated layouts each move 512 bytes, and the slotted layout moves 64 bytes. Appends relocate zero existing bytes in all three layouts.

With deeper inserts, rotation propagates displaced samples across blocks. The changes at block boundaries reflect the dependence on landing position and endpoint work in Equation~\ref{eq:rotation-movement}. In the 256 KiB chunk at depth 8,192, rotation moves 4,192 bytes, compared with 16,384 bytes for slotted and 131,072 bytes for packed. These correspond to 74.4\% and 96.8\% less relocation, respectively. At depth 512, rotation moves 2,352 bytes at 64 KiB and 848 bytes at 256 KiB, while slotted storage moves 1,024 bytes in both. The two prefill histories produce identical relocation counts at every tested depth. Lookup, pivot updates, growth, splits and read costs enter the service model separately.

\subsection{Lateness distance and burst grouping inside Redis}\label{sec:matched-depth}
\begin{figure*}[t]
\centering
\pgfplotsset{pattern axis/.style={paper axis,width=.98\linewidth,height=2.17in,
  xmin=.7,xmax=4.3,ymin=-6,ymax=29,xtick={1,2,3,4},ytick={-5,0,10,20},
  xticklabels={{\shortstack{Near\\scattered}},{\shortstack{Near\\burst}},
               {\shortstack{Deep\\scattered}},{\shortstack{Deep\\burst}}},
  xmajorgrids=false}}
\begin{minipage}[t]{.49\linewidth}\centering
\begin{tikzpicture}
\begin{axis}[pattern axis,title={Writes only},ylabel={Rotation gain vs. packed (\%)}]
\addplot[black!40,dotted,forget plot] coordinates {(.7,0) (4.3,0)};
\addplot[packedblue,thick,mark=square*] table[x=x,y=small]{\PatternWrites};
\addplot[rotation,thick,mark=*] table[x=x,y=large]{\PatternWrites};
\end{axis}
\end{tikzpicture}
\end{minipage}\hfill
\begin{minipage}[t]{.49\linewidth}\centering
\begin{tikzpicture}
\begin{axis}[pattern axis,title={One read per ten writes},
  legend style={at={(.5,.95)},anchor=north,legend columns=2}]
\addplot[black!40,dotted,forget plot] coordinates {(.7,0) (4.3,0)};
\addplot[packedblue,thick,mark=square*] table[x=x,y=small]{\PatternMixed};
\addlegendentry{64 KiB}
\addplot[rotation,thick,mark=*] table[x=x,y=large]{\PatternMixed};
\addlegendentry{256 KiB}
\end{axis}
\end{tikzpicture}
\end{minipage}
\caption{Matched Redis replays with 50\% late writes. Near delays span 1--64 nominal sample intervals and deep delays span 4,096--8,192. Each point is the median paired throughput gain over packed storage across six trials.}
\label{fig:depth-sweep}
\Description{Paired throughput gains compare near and deep arrivals with scattered and burst patterns, for writes alone and one range read per ten writes.}
\end{figure*}
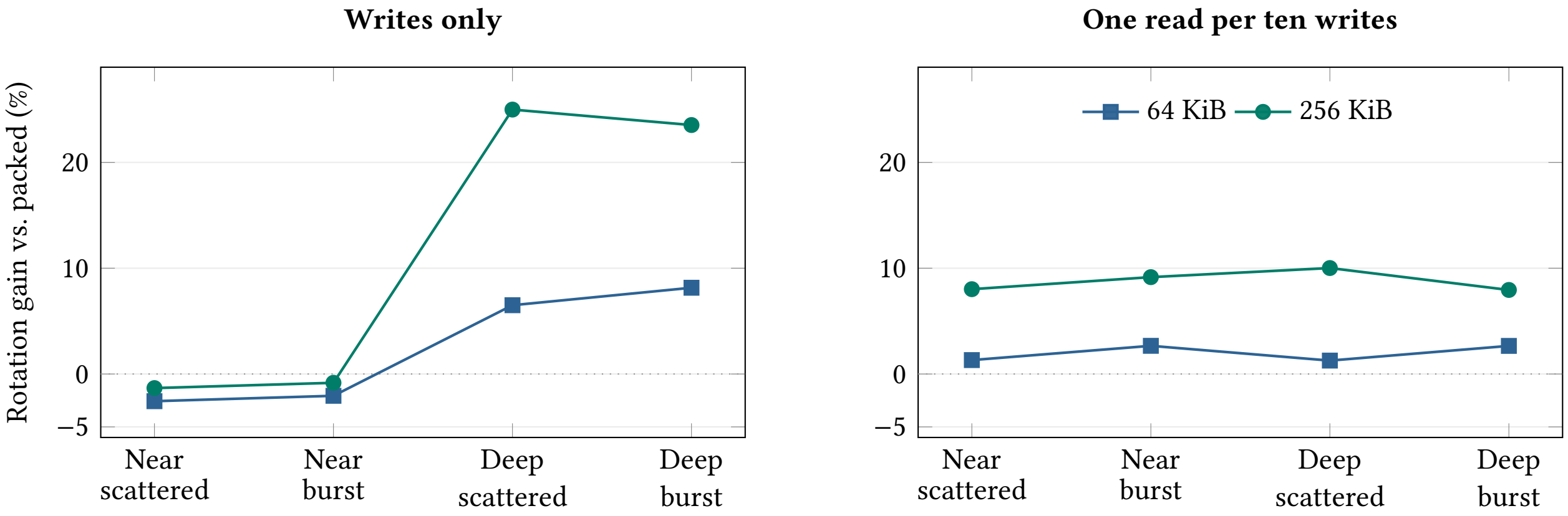

The matched Redis experiment records the contribution of chunk size and lateness distance under one allocation policy. Figure~\ref{fig:depth-sweep} holds the late fraction at 50\%. At 256 KiB on writes alone, deep arrivals give rotation a 23.5--25.0\% lead over packed storage, while near-tail arrivals give packed storage a lead of about 1\%. At 64 KiB, the corresponding deep-arrival gains are 6.5--8.2\%. Across the tested write-only cases, changing depth has a larger effect than regrouping late writes into 64-write bursts. One range read per ten writes narrows the 256 KiB deep-arrival gains to 7.9--10.0\%. The full 10\% and 50\% sweep appears in \patternresults.

The slotted control remains competitive with rotation. For 256 KiB deep write-only workloads, its throughput exceeds rotation's by 5--7\% and its reported bytes per series are about 19\% higher. In the scattered case, the median counts are two in-window splits for packed and rotation and zero for slotted, summed across both keys. Counts describe the replay's chunk boundaries. Section~\ref{sec:write-diagnostics} reports split-phase time, copy volume and occupancy distributions in separate diagnostic runs.

\subsection{Recorded recovery and completion-order workloads}\label{sec:recorded-results}
Table~\ref{tab:depth} reports the number of existing samples a late insert would shift inside its target packed chunk. The same fraction of late writes can correspond to very different suffix lengths. Both ocean recoveries exceed 97\% late, while their 256 KiB median suffix lengths differ by more than an order of magnitude. On the completion-order Citi Bike replay, 78.4\% of writes are late and the median late write shifts seven samples. The NOAA nominal-hour replay also has a high late fraction and generally short shifts at 64 KiB. The complete Binance, BitMEX and OKX files contain 229,564, 1,460,963 and 70,079 trades, respectively. Across those days, exchange timestamps never decrease in collector receipt order.

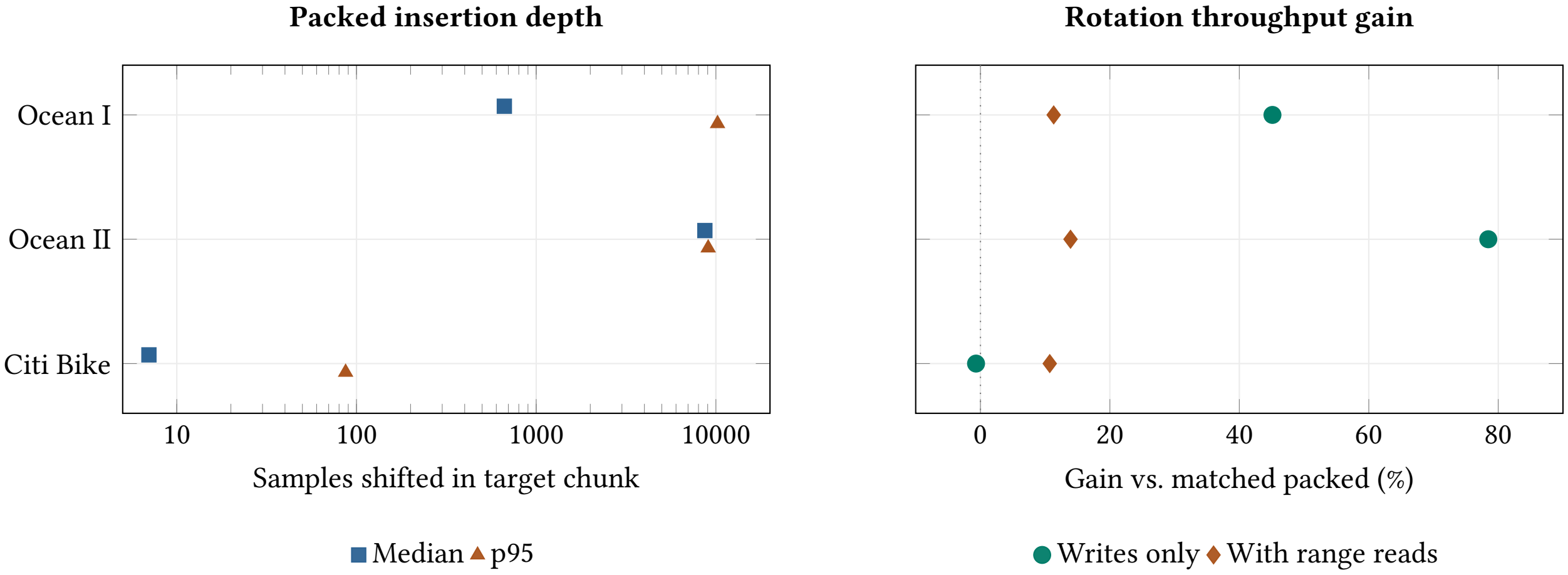
\begin{figure*}[t]
\centering
\pgfplotsset{field axis/.style={paper axis,width=.98\linewidth,height=2.07in,
  ymin=.6,ymax=3.4,ytick={1,2,3},y dir=reverse,ymajorgrids=true,
  legend style={at={(.5,-.33)},anchor=north,legend columns=2}}}
\begin{minipage}[t]{.49\linewidth}\centering
\begin{tikzpicture}
\begin{axis}[field axis,title={Packed insertion depth},xmode=log,xmin=5,xmax=20000,
  xtick={10,100,1000,10000},xticklabels={10,100,1000,10000},
  yticklabels={Ocean I,Ocean II,Citi Bike},xlabel={Samples shifted in target chunk}]
\addplot[only marks,packedblue,mark=square*,mark size=2.1pt] table[x=median,y expr=\thisrow{y}-.07]{\FieldDepthPlotData};
\addlegendentry{Median}
\addplot[only marks,readorange,mark=triangle*,mark size=2.3pt] table[x=p95,y expr=\thisrow{y}+.07]{\FieldDepthPlotData};
\addlegendentry{p95}
\end{axis}
\end{tikzpicture}
\end{minipage}\hfill
\begin{minipage}[t]{.49\linewidth}\centering
\begin{tikzpicture}
\begin{axis}[field axis,title={Rotation throughput gain},xmin=-10,xmax=90,
  xtick={0,20,40,60,80},yticklabels={,,},xlabel={Gain vs. matched packed (\%)}]
\addplot[black!50,dotted,forget plot] coordinates {(0,.6) (0,3.4)};
\addplot[only marks,rotation,mark=*,mark size=2.5pt] table[x=writes,y=y]{\FieldDepthPlotData};
\addlegendentry{Writes only}
\addplot[only marks,readorange,mark=diamond*,mark size=2.6pt] table[x=mixed,y=y]{\FieldDepthPlotData};
\addlegendentry{With range reads}
\end{axis}
\end{tikzpicture}
\end{minipage}
\caption{Insertion depth and throughput at 256 KiB. The left panel shows conditional median and p95 suffix lengths on a logarithmic scale. The right panel shows median paired gains for writes alone and one range read per ten writes.}
\label{fig:trace-depth}
\Description{The left panel shows median and p95 packed insertion depth for Ocean I, Ocean II and Citi Bike. The right panel shows rotation gains with and without range queries.}
\end{figure*}

At 256 KiB, rotation improves write throughput over matched packed by 45.1\% on Ocean I and 78.5\% on Ocean II, winning all six paired trials on each. Almost a third of the Ocean I writes and 59\% of the Ocean II writes would shift at least 4,096 samples in the packed baseline. Rotation and packed have similar write throughput on Citi Bike. At 64 KiB, packed has slightly higher write throughput on all three traces. Adding a two-minute range read per ten writes at 256 KiB yields rotation gains of 11.3\% and 13.9\% on the two ocean traces. The 10.7\% mixed-workload gain on Citi Bike comes with shorter server range times (2.83 versus 5.78 $\mu$s) and similar server write times (0.77 versus 0.75 $\mu$s). See Table~\ref{tab:trace-throughput} and Figure~\ref{fig:trace-depth}.

\begin{table*}[t]
\centering\small
\setlength{\tabcolsep}{4pt}
\caption{Depth of late inserts in the modeled packed layout. Counts and late percentages refer to the timed writes in one series. Suffix lengths are conditional on being late. Dashes denote unavailable or undefined values.}
\label{tab:depth}
\begin{tabular}{lrrrrrr}
\toprule
& & & \multicolumn{2}{c}{64 KiB} & \multicolumn{2}{c}{256 KiB} \\
Trace & Timed writes & Late (\%) & Median & p95 & Median & p95 \\
\midrule
NOAA & 3,727 & 96.9 & 38 & 1,128 & \textemdash{} & \textemdash{} \\
Ocean I & 32,768 & 98.6 & 377 & 2,991 & 665 & 10,213 \\
Ocean II & 32,778 & 97.7 & 489 & 980 & 8,682 & 9,059 \\
Citi Bike & 32,768 & 78.4 & 7 & 86 & 7 & 87 \\
Binance & 16,384 & 0.0 & \textemdash{} & \textemdash{} & \textemdash{} & \textemdash{} \\
\bottomrule
\end{tabular}
\end{table*}

\begin{table*}[t]
\centering\small
\setlength{\tabcolsep}{4pt}
\caption{Write-only throughput on the two ocean recoveries and the Citi Bike completion-order replay. Entries are median thousands of writes per second across six trials.}
\label{tab:trace-throughput}
\begin{tabular}{lrrrrr}
\toprule
& & \multicolumn{4}{c}{Thousands of writes/s (higher is better)} \\
Trace & KiB & Redis uncompressed & Matched packed & Rotated & Slotted \\
\midrule
Ocean I & 64 & 384.2 & 603.0 & 588.3 & 614.4 \\
Ocean I & 256 & 179.5 & 401.9 & 583.2 & 600.3 \\
Ocean II & 64 & 368.2 & 603.2 & 587.2 & 613.9 \\
Ocean II & 256 & 159.7 & 316.8 & 564.6 & 595.1 \\
Citi Bike & 64 & 469.2 & 638.5 & 631.9 & 635.6 \\
Citi Bike & 256 & 248.6 & 633.3 & 630.9 & 623.3 \\
\bottomrule
\end{tabular}
\end{table*}

At 256 KiB, slotted writes are about 3\% faster than rotation on Ocean I and 5\% faster on Ocean II. Table~\ref{tab:trace-memory} quantifies the reported memory tradeoff. Rotation uses 20\% more memory than packed on Ocean I and 12\% less on Ocean II. Slotted uses about 28\% more memory than rotation on Ocean II. Final occupancy and spare capacity affect the estimate. On Citi Bike, packed ends with four chunks and the other matched layouts end with five.

\begin{table}[tbp]
\centering\small
\setlength{\tabcolsep}{4pt}
\caption{Reported memory after the 256 KiB write-only replay. Values are median per-series TS.INFO estimates in KiB.}
\label{tab:trace-memory}
\begin{tabular}{lrrrr}
\toprule
& \multicolumn{4}{c}{KiB per series (lower is better)} \\
Trace & Redis uncompressed & Matched packed & Rotated & Slotted \\
\midrule
Ocean I & 1,089 & 1,059 & 1,276 & 1,333 \\
Ocean II & 1,233 & 1,218 & 1,077 & 1,377 \\
Citi Bike & 1,057 & 1,027 & 1,284 & 1,283 \\
\bottomrule
\end{tabular}
\end{table}

\subsection{Stock compressed Redis}\label{sec:compression}
\begin{figure*}[t]
\centering
\pgfplotsset{compression axis/.style={paper axis,width=.98\linewidth,height=2.15in,
  ybar,bar width=20pt,xmin=.55,xmax=2.45,xtick={1,2},xticklabels={NOAA,Binance},
  xmajorgrids=false}}
\begin{minipage}[t]{.49\linewidth}\centering
\begin{tikzpicture}
\begin{axis}[compression axis,title={Write throughput},ylabel={Thousands of writes/s},ymin=0,ymax=740,
  ytick={0,200,400,600}]
\addplot[fill=original!72,draw=original] table[x=x,y=compressed]{\CompressionPlotData};
\addplot[fill=rotation!72,draw=rotation] table[x=x,y=rotated]{\CompressionPlotData};
\end{axis}
\end{tikzpicture}
\end{minipage}\hfill
\begin{minipage}[t]{.49\linewidth}\centering
\begin{tikzpicture}
\begin{axis}[compression axis,title={Reported memory},ylabel={Bytes per stored sample},ymin=0,ymax=21,
  ytick={0,5,10,15,20}]
\addplot[fill=original!72,draw=original] table[x=x,y=compressedBytes]{\CompressionPlotData};
\addplot[fill=rotation!72,draw=rotation] table[x=x,y=rotatedBytes]{\CompressionPlotData};
\end{axis}
\end{tikzpicture}
\end{minipage}
\par\smallskip
{\footnotesize\textcolor{original!72}{\rule{8pt}{5pt}}\ Redis compressed\qquad
 \textcolor{rotation!72}{\rule{8pt}{5pt}}\ Rotated\par}
\caption{Compression tradeoff in the 4 KiB write-only replays. Memory normalizes each layout's final TS.INFO estimate by the number of stored samples. NOAA replay uses observed temperatures and source order for receipt ties.}
\label{fig:compression}
\Description{Write throughput and reported bytes per stored sample compare compressed Redis with rotation on NOAA and Binance replays.}
\end{figure*}
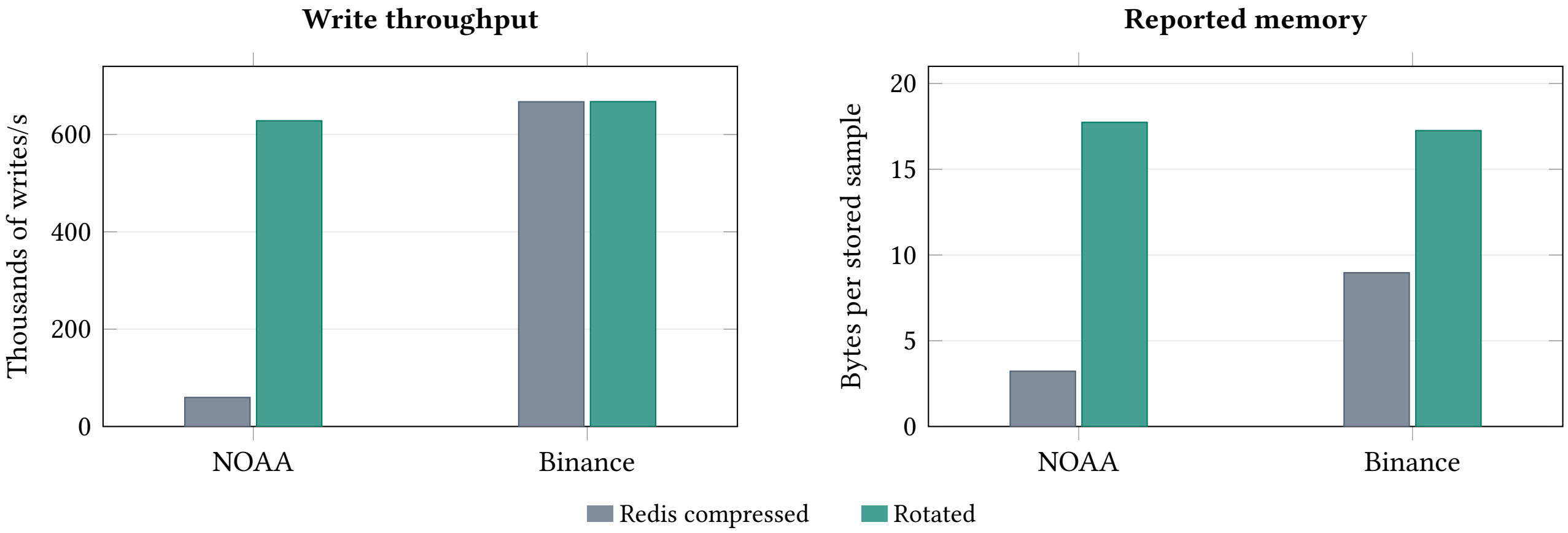

Figure~\ref{fig:compression} compares uncompressed rotation with Redis's default compressed layout at the default 4 KiB chunk target. For NOAA temperatures, the median rates are 628,000 and 60,000 writes per second, respectively. The other uncompressed layouts run at similar rates to rotation. Compression uses about 82\% less reported memory than rotation. The comparison with ordinal values on the same timestamps gives a similar order-of-magnitude throughput gap. With one read per ten writes and recorded temperatures, the median command rates narrow to approximately 40,000 for rotation and 26,000 for compressed Redis.

The in-order Binance replay produces about 667,000 writes per second for each layout in the figure. Compression uses about 48\% less reported memory. Redis's historical insert path decodes and rebuilds the affected compressed chunk \cite{redisBackfill}; the two traces illustrate why the write cost depends on arrival order. \recordedresults{} includes the 64 KiB compression tests and the Binance runs at 256 KiB.

\subsection{Data movement, allocation, and occupancy}
\label{sec:write-diagnostics}
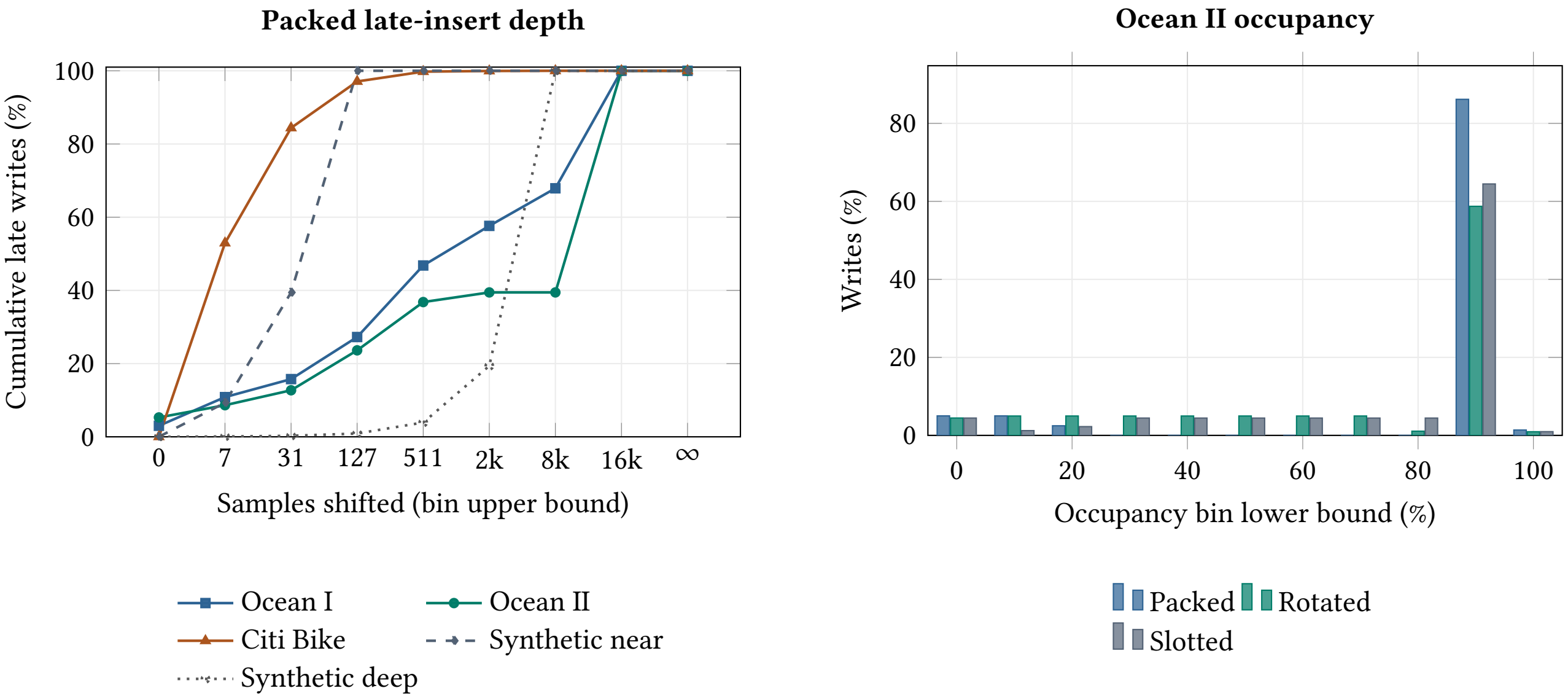
\begin{figure*}[t]
\centering
\pgfplotsset{diagnostic distribution/.style={paper axis,width=.98\linewidth,height=2.19in,
  ymin=0,legend style={at={(.5,-.38)},anchor=north,legend columns=2}}}
\begin{minipage}[t]{.49\linewidth}\centering
\vspace{0pt}
\begin{tikzpicture}
\begin{axis}[diagnostic distribution,title={Packed late-insert depth},ymax=101,
  xtick={0,1,2,3,4,5,6,7,8},xticklabels={0,7,31,127,511,2k,8k,16k,$\infty$},
  xlabel={Samples shifted (bin upper bound)},ylabel={Cumulative late writes (\%)}]
\addplot[packedblue,thick,mark=square*,mark size=1.2pt] table[x=x,y=oceanI]{\DiagnosticDepthData};
\addlegendentry{Ocean I}
\addplot[rotation,thick,mark=*,mark size=1.2pt] table[x=x,y=oceanII]{\DiagnosticDepthData};
\addlegendentry{Ocean II}
\addplot[readorange,thick,mark=triangle*,mark size=1.3pt] table[x=x,y=citi]{\DiagnosticDepthData};
\addlegendentry{Citi Bike}
\addplot[original,thick,dashed,mark=diamond*,mark size=1.3pt] table[x=x,y=near]{\DiagnosticDepthData};
\addlegendentry{Synthetic near}
\addplot[black!65,thick,dotted,mark=o,mark size=1.1pt] table[x=x,y=deep]{\DiagnosticDepthData};
\addlegendentry{Synthetic deep}
\end{axis}
\end{tikzpicture}
\end{minipage}\hfill
\begin{minipage}[t]{.49\linewidth}\centering
\vspace{0pt}
\begin{tikzpicture}
\begin{axis}[diagnostic distribution,title={Ocean II occupancy},ybar=0.3pt,bar width=3.8pt,
  xmin=-5,xmax=105,xtick={0,20,40,60,80,100},
  xlabel={Occupancy bin lower bound (\%)},ylabel={Writes (\%)}]
\addplot[fill=packedblue!75,draw=packedblue] table[x=x,y=packed]{\DiagnosticOccupancyData};
\addlegendentry{Packed}
\addplot[fill=rotation!75,draw=rotation] table[x=x,y=rotated]{\DiagnosticOccupancyData};
\addlegendentry{Rotated}
\addplot[fill=original!73,draw=original] table[x=x,y=slotted]{\DiagnosticOccupancyData};
\addlegendentry{Slotted}
\end{axis}
\end{tikzpicture}
\end{minipage}
\caption{Distributions at 256 KiB. The depth bins mark exact upper bounds through 511, then 2,047, 8,191, 16,383, and all remaining depths. Occupancy is measured before inserting into the destination chunk after any split. The final occupancy bin contains exactly full chunks.}
\label{fig:diagnostic-distributions}
\Description{A cumulative depth distribution contrasts ocean, Citi Bike and synthetic workloads. An occupancy histogram compares all three layouts on Ocean II.}
\end{figure*}

Table~\ref{tab:diagnostic-writes} reports mean packed insertion depth and ordinary movement; growth and split costs are reported separately below. At 256 KiB, rotation reduces ordinary insertion movement by factors of 22 and 31 relative to packed storage on Ocean I and Ocean II, respectively. Including growth and split copies, the reductions in counted copying are 12.6-fold and 17.6-fold. On Ocean II, 61\% of late inserts in the packed layout shift at least 2,048 samples. On Citi Bike, 84\% shift fewer than 32. At the same 50\% late share, the synthetic deep workload moves about 92 times as many bytes per packed write as the near workload. Figure~\ref{fig:diagnostic-distributions} shows the distribution behind these averages.

\begin{table}[tbp]
\centering\small
\caption{Insertion depth and ordinary movement at 256 KiB. Depth is the mean suffix length for historical writes in packed. Movement counts existing sample or slot bytes relocated per write, including appends in the denominator. Each entry is the median of three trial means.}
\label{tab:diagnostic-writes}
\begin{tabular}{@{}lrrrr@{}}
\toprule
& \multicolumn{1}{c}{Packed depth} & \multicolumn{3}{c}{KiB/write (lower is better)} \\
\cmidrule(l){3-5}
Workload & Samples & Packed & Rotated & Slotted \\
\midrule
\WriteDiagnosticHeadline
\bottomrule
\end{tabular}
\end{table}

Ocean II's mean destination occupancy was 89\% for packed, 76\% for rotation, and 82\% for slotted. All three layouts split four times across the two series. Median trial means were 8.8, 23.4, and 20.4~$\mu$s per split, respectively. Growth adds another 3,221, 2,201, and 2,306 bytes of copying per write, respectively. The corresponding final process RSS increases over the empty server were 4.98, 4.02, and 5.30 MiB. \diagnosticresults{} report both chunk sizes and include new-chunk allocations, growth events, and split counts and costs.

On Apple Silicon, slotted writes 3--5\% faster than rotation in the 256 KiB ocean replays despite greater ordinary movement. Its contiguous 16-bit identifier shifts and rotation's inter-block sample moves and pivot updates motivate separate cost terms. Growth frequency and cost also matter: on Ocean II, rotation copies almost as many bytes during growth as during ordinary insertion.

\subsection{Citi Bike range time and temporary buffers}
\label{sec:range-diagnostics}
An uninstrumented rerun of the 256 KiB Citi Bike mixed schedule (Figure~\ref{fig:trace-depth}) gives 5.10 and 2.44~$\mu$s per server range for packed and rotation. The gap persists on the final data with original chunk boundaries, but sorted snapshots with identical boundaries yield 2.19 and 2.27~$\mu$s. The 64 KiB mixed replay also shows near parity. Table~\ref{tab:diagnostic-range} includes both controls and slotted results.

\begin{table}[tbp]
\centering\small
\caption{Citi Bike server range time in $\mu$s per call (lower is better). Each entry is the median of six trial means. The two scratch-allocation rows use the instrumented builds, and the other rows use the original timing builds. Snapshot labels refer to chunk boundaries.}
\label{tab:diagnostic-range}
\begin{tabular}{@{}rlrrr@{}}
\toprule
KiB & Setup & Packed & Rotated & Slotted \\
\midrule
\RangeDiagnosticHeadline
\bottomrule
\end{tabular}
\end{table}

\begin{figure*}[t]
\centering
\begin{tikzpicture}
\begin{axis}[paper axis,ybar stacked,bar width=20pt,width=.91\linewidth,height=2.65in,
  xmin=.5,xmax=6.5,ymin=0,ymax=6.25,xtick={1,2,3,4,5,6},
  xticklabels={Packed,Rotated,Slotted,Packed,Rotated,Slotted},
  ylabel={Server time per range call ($\mu$s)},
  legend style={at={(.5,-.20)},anchor=north,legend columns=4}]
\addplot[fill=readorange!78,draw=readorange] table[x=x,y=scratch]{\DiagnosticRangeData};
\addlegendentry{Scratch growth}
\addplot[fill=packedblue!75,draw=packedblue] table[x=x,y=lookup]{\DiagnosticRangeData};
\addlegendentry{Lookup}
\addplot[fill=rotation!78,draw=rotation] table[x=x,y=materialize]{\DiagnosticRangeData};
\addlegendentry{Materialization}
\addplot[fill=original!23,draw=original!70] table[x=x,y=other]{\DiagnosticRangeData};
\addlegendentry{Other server time}
\draw[black!50,densely dashed] (axis cs:3.5,0) -- (axis cs:3.5,5.9);
\node[font=\small] at (axis cs:2,5.86) {Ordinary scratch allocation};
\node[font=\small] at (axis cs:5,5.86) {Common scratch allocation};
\end{axis}
\end{tikzpicture}
\caption{Range time by phase in the instrumented 256 KiB Citi Bike mixed replay. Measured phases are medians of trial means. Other is the residual after subtracting the displayed phase medians from median total server time. The common allocation preserves each layout's original chunk boundaries and query replies.}
\label{fig:diagnostic-range}
\Description{Stacked server range times separate scratch allocation, lookup, materialization and residual time before and after a common allocation intervention.}
\end{figure*}
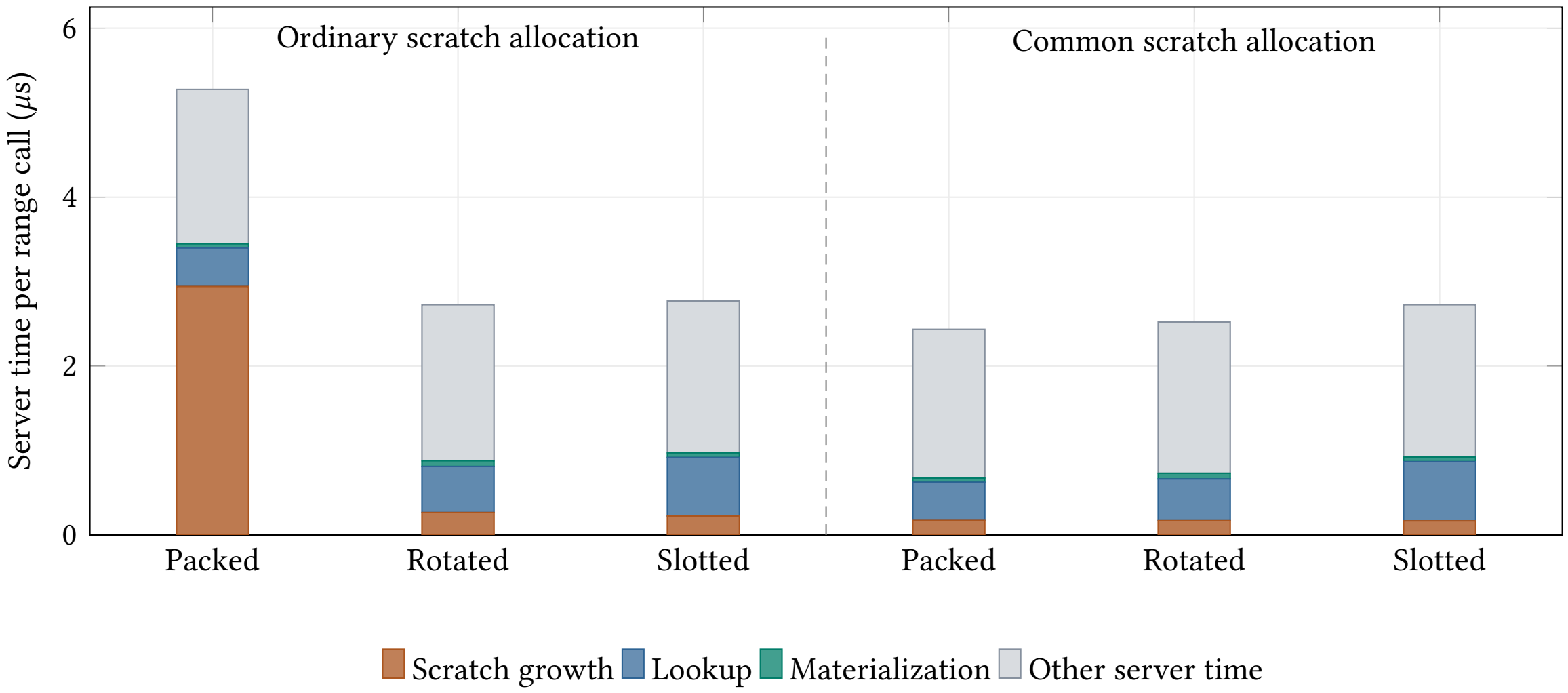

The Redis Time Series iterator grows its temporary timestamp and value arrays to accommodate the full chunk before processing the requested interval. In the 256 KiB instrumented mixed replay, packed and rotation both visit about three chunks per query and return about five rows. Packed spends 2.94~$\mu$s per query growing the scratch arrays, compared with 0.27~$\mu$s for rotation and 0.23~$\mu$s for slotted. Packed's measured timestamp lookup and result materialization are slightly faster than rotation's. Figure~\ref{fig:diagnostic-range} separates these costs from the remainder of server time.

The instrumented control retains the original mixed sequence; hashes verify unchanged chunk boundaries and replies within each layout. Allocating 24,576 samples (384 KiB across both arrays) at the first resize gives one growth request per range. Packed falls from 5.28 to 2.44~$\mu$s and rotation from 2.73 to 2.52~$\mu$s. Iterator scratch allocation thus explains most of the original range-time gap on the Apple Silicon host.

\subsection{Targeted Linux/x86-64 validation}\label{sec:linux}
We repeat Ocean II writes and Citi Bike writes/mixed reads at 256 KiB on an Intel Xeon D-1521 (four cores, eight hardware threads, 31.2 GiB OS-visible RAM), with Ubuntu 24.04.4 and kernel 6.8.0-124. The C++20 bridge uses GCC 13.3 with \command{-O3 -DNDEBUG}; Redis 8.10.1 with TimeSeries 8.10.0 reports jemalloc 5.3.0. CPU affinity spans all eight threads; frequency scaling remains enabled. Each layout has six paired repetitions of each case's 65,536-record trace, with Ocean II/Citi Bike prefills of 32,758/32,768 and the original two-minute mixed-read schedule. Seeds vary query windows and execution order, not the recorded writes. Input hashes, commands and all trials are archived.

\begin{table}[tbp]
\centering\small
\caption{Linux replay at 256 KiB. Packed is median thousands of commands/s; gains are medians of six within-trial throughput ratios. R: rotated; S: slotted; P: packed. Mixed throughput counts writes and reads.}
\label{tab:linux}
\begin{tabular}{@{}lrrr@{}}
\toprule
Case & Packed & R vs.\ P & S vs.\ P \\
\midrule
\LinuxHeadline
\bottomrule
\end{tabular}
\end{table}

Rotation gains 41.8\% over packed on Ocean II (36.9--50.9\% across pairs), but has a $-2.1\%$ median change on Citi Bike writes. The mixed gain is 12.5\% (2.3--21.5\%). Rotation beats packed in all six pairs for Ocean II and Citi Bike mixed. Slotted's median Ocean II lead over rotation is 5.4\%, with four wins and two losses. This corroborates the deep-versus-shallow contrast without establishing a consistent ordering of rotated and slotted storage. The Linux mixed run does not repeat the scratch-allocation intervention; its causal conclusion remains specific to the Apple Silicon controls.

\ifdefined\extendedversion
\clearpage
\section{Complete matched replay summaries}
\label{app:replay-results}
These tables summarize every matched synthetic and recorded-data replay. Each trial records throughput, latency, memory and chunk counters.

\subsection{Synthetic arrival patterns}
W denotes writes only. R10 adds one short range read per ten writes. Near delays span 1--64 nominal sample intervals, deep delays span 4,096--8,192, and burst workloads group late writes into runs of 64. Each case has six paired trials. The final column reports the median trial-by-trial percentage gain of rotation over matched packed.

\begingroup
\small
\setlength{\tabcolsep}{4.2pt}
\begin{longtable}{@{}rrlllrrrrr@{}}
\caption{All 32 synthetic pattern cases. Rates are median thousands of commands/s (higher is better).}
\label{tab:all-patterns}\\
\toprule
KiB & Late (\%) & Mix & Depth & Pattern & Redis U & Packed & Rotated & Slotted & Gain (\%) \\
\midrule
\endfirsthead
\toprule
KiB & Late (\%) & Mix & Depth & Pattern & Redis U & Packed & Rotated & Slotted & Gain (\%) \\
\midrule
\endhead
\bottomrule
\endlastfoot
\PatternReplayRows
\end{longtable}
\endgroup

\clearpage
\subsection{Recorded and completion-order replays}
Redis U and Redis C refer to the built-in uncompressed and compressed modes. Packed, rotated and slotted use the shared experimental adapter. F preserves file order within receipt ties, and E orders ties by event time. W denotes writes only, and R10 adds one range read per ten writes. For NOAA, the original sample uses ordinal values with the full archive window. The temperature and ordinal sensitivity runs omit records without temperatures. NOAA original and NOAA temperatures have twelve trials per case. Other replays have six. A dash indicates an untested layout.

\begingroup
\small
\setlength{\tabcolsep}{5pt}
\renewcommand{\arraystretch}{.94}
\setlength{\LTpre}{6pt}
\begin{longtable}{@{}lrlcrrrrr@{}}
\caption{All recorded and completion-order replay cases. Rates are median thousands of commands/s (higher is better).}
\label{tab:all-observed}\\
\toprule
Trace & KiB & Mix & Ties & Redis U & Packed & Rotated & Slotted & Redis C \\
\midrule
\endfirsthead
\toprule
Trace & KiB & Mix & Ties & Redis U & Packed & Rotated & Slotted & Redis C \\
\midrule
\endhead
\bottomrule
\endlastfoot
\ObservedReplayRows
\end{longtable}
\endgroup

\clearpage
\clearpage
\section{Write and range diagnostic summaries}
\label{app:diagnostics}

\subsection{Write costs and memory}
The write experiments have three paired trials per case, with both recorded ocean recoveries, the Citi Bike replay, and synthetic scattered arrivals at 50\% late. Counts sum the two replayed series. Depth is conditional on a historical insert, while occupancy and bytes per write average all writes. Each displayed value is the median across trials. The trial CSV includes separate sample and slot relocation bytes, backing-vector reallocation counts, and depth and occupancy bins.

\begingroup
\small
\setlength{\tabcolsep}{5pt}
\begin{longtable}{@{}lrlrrrrr@{}}
\caption{Insertion depth, occupancy, and memory by layout and chunk size. RSS increase is final process RSS minus the empty-server baseline; it covers both series and their prefill.}
\label{tab:all-write-depth-memory}\\
\toprule
Workload & KiB & Layout & \shortstack{Mean depth\\(samples)} & \shortstack{Occupancy\\(\%)} &
\shortstack{Moved\\(KiB/write)} & \shortstack{Per series\\(MiB)} & \shortstack{RSS increase\\(MiB)} \\
\midrule
\endfirsthead
\toprule
Workload & KiB & Layout & \shortstack{Mean depth\\(samples)} & \shortstack{Occupancy\\(\%)} &
\shortstack{Moved\\(KiB/write)} & \shortstack{Per series\\(MiB)} & \shortstack{RSS increase\\(MiB)} \\
\midrule
\endhead
\bottomrule
\endlastfoot
\WriteDepthMemoryRows
\end{longtable}
\endgroup

\clearpage
\subsection{Allocation and split costs}
The counters record new-chunk allocations, buffer growths, and splits during replay. Growth copies count live entries copied when the backing vectors change capacity. Split copies include the new chunk contents and logical normalization writes in the rotated layout.

\begingroup
\footnotesize
\setlength{\tabcolsep}{4.5pt}
\begin{longtable}{@{}lrlrrrrrrrr@{}}
\caption{Allocation and split costs by phase. Times are medians of per-trial mean microseconds per event. The last two columns give logical bytes copied per write in each phase. A dash indicates no events in the median trial count.}
\label{tab:all-write-allocations}\\
\toprule
& & & \multicolumn{2}{c}{New chunks} & \multicolumn{2}{c}{Buffer growth} &
\multicolumn{2}{c}{Splits} & \multicolumn{2}{c}{B/write} \\
\cmidrule(lr){4-5}\cmidrule(lr){6-7}\cmidrule(lr){8-9}\cmidrule(l){10-11}
Workload & KiB & Layout & Count & $\mu$s & Count & $\mu$s & Count & $\mu$s & Growth & Split \\
\midrule
\endfirsthead
\toprule
& & & \multicolumn{2}{c}{New chunks} & \multicolumn{2}{c}{Buffer growth} &
\multicolumn{2}{c}{Splits} & \multicolumn{2}{c}{B/write} \\
\cmidrule(lr){4-5}\cmidrule(lr){6-7}\cmidrule(lr){8-9}\cmidrule(l){10-11}
Workload & KiB & Layout & Count & $\mu$s & Count & $\mu$s & Count & $\mu$s & Growth & Split \\
\midrule
\endhead
\bottomrule
\endlastfoot
\WriteAllocationRows
\end{longtable}
\endgroup

\clearpage
\subsection{Citi Bike range costs}
The instrumented range experiments have six paired trials per case. Each value is the median of the per-query means of the six trials. KiB requested sums the sizes requested for the timestamp and value arrays at each resize. Lookup finds the bounds within each visited chunk. Materialization decodes and copies samples into the result arrays.

\begingroup
\footnotesize
\setlength{\tabcolsep}{4.5pt}
\begin{longtable}{@{}rllrrrrrrr@{}}
\caption{Citi Bike counters and measured phases per range call. The original snapshot preserves the layout's final replay boundaries. The matched snapshot uses identical boundaries across layouts.}
\label{tab:all-range-phases}\\
\toprule
& & & \multicolumn{4}{c}{Counts and buffer requests} & \multicolumn{3}{c}{Time ($\mu$s)} \\
\cmidrule(lr){4-7}\cmidrule(l){8-10}
KiB & Setup & Layout & Chunks & Rows & Resizes & KiB & Lookup & Output & Resize \\
\midrule
\endfirsthead
\toprule
& & & \multicolumn{4}{c}{Counts and buffer requests} & \multicolumn{3}{c}{Time ($\mu$s)} \\
\cmidrule(lr){4-7}\cmidrule(l){8-10}
KiB & Setup & Layout & Chunks & Rows & Resizes & KiB & Lookup & Output & Resize \\
\midrule
\endhead
\bottomrule
\endlastfoot
\RangePhaseRows
\end{longtable}
\endgroup

\clearpage
\section{Targeted Linux validation}
\label{sec:linux-complete}
These tables summarize all 54 measurements from the targeted Linux run. Six paired repetitions compare the three matched layouts at 256 KiB. Ocean II uses writes alone; Citi Bike uses writes alone and its original two-minute range schedule. The same recorded write trace is repeated, while seeds vary query windows and execution order. The raw CSVs, projected input bytes, per-pair ratios, exact commands, binary hashes and environment records are in the artifact's Linux results directory.

The host reports an Intel Xeon D-1521 with four physical cores and eight hardware threads, 31.24 GiB OS-visible memory, Ubuntu 24.04.4, kernel 6.8.0-124, GCC 13.3 and glibc 2.39. Redis 8.10.1 reports jemalloc 5.3.0; TimeSeries is v8.10.0. Affinity allows all eight threads; the \command{schedutil} governor and turbo remain enabled. The visible cgroup hierarchy records no CPU quota or throttling, and no virtualization or CPU steal time is detected. These environment records do not prove constant frequency or exclude short scheduling disturbances.

\begin{table}[H]
\centering\small
\caption{Linux absolute medians across six trials. Commands include scheduled reads; writes/s uses the protocol's write count. Server cost includes add and range execution time per write. TS.INFO memory is a per-series estimate, not process RSS.}
\label{tab:linux-absolute}
\begin{tabular}{@{}llrrrr@{}}
\toprule
Case & Layout & kcmd/s & kwrites/s & Server $\mu$s/write & KiB/series \\
\midrule
\LinuxAbsoluteRows
\bottomrule
\end{tabular}
\end{table}

\begin{table}[H]
\centering\small
\caption{Linux paired comparisons. Positive gains favor the first layout. Range gives minimum and maximum percentage gains over six pairs; W/T/L counts wins, ties and losses. Server gains invert total server cost per write, including reads. No trial is excluded.}
\label{tab:linux-paired}
\begin{tabular}{@{}llrrrr@{}}
\toprule
Case & Comparison & Median gain & Range (\%) & W/T/L & Server gain \\
\midrule
\LinuxPairedRows
\bottomrule
\end{tabular}
\end{table}

Ocean II slotted trial 2 is unusually fast, while Citi Bike slotted trial 5 is slow in both its write-only and mixed cases. These trials retain the expected inputs, memory estimates, chunk counts, growth counts and split counts; the logs record no failure that justifies excluding them. Slotted-versus-rotated differences therefore require more caution than the consistent rotated-versus-packed Ocean II result. The summaries preserve the original trials and their spread; six repeated pairs do not establish a population-level significance claim.

This run checks another hardware/software configuration. CPU, operating system, compiler and allocator configuration change together, so it does not isolate an architectural effect. The mixed replay measures end-to-end behavior; Linux allocation controls and process-RSS measurements are not part of this timing set.

\clearpage
\fi

\section{Related work and implications}\label{sec:related}
\paragraph{Mutable ordered layouts.}
Gapped Library Sort shortens insertion shifts using free slots in randomized batch sorting~\cite{library}; adaptive packed-memory arrays maintain dynamic sorted sequences through gaps and rebalancing~\cite{pma}. Rotated Sort~\cite{lamwong} establishes insertion, query and space bounds for circular-list blocks and also studies recursive structures and a distinct gapped Rotated Library Sort. We compare its gap-free, explicit-pivot two-level layout with packed and slotted Redis chunks, accounting for allocation, occupancy, insertion depth and range access. Buffering and gap-based alternatives also require comparison of query visibility, space and maintenance policies.

Gorilla introduced delta-of-delta timestamps and XOR-encoded values for in-memory time series~\cite{gorilla}. RedisTimeSeries adopted this compression, benchmarking ingestion and queries in version 1.2~\cite{redis12}. Its version 1.4 study varied lateness share, chunk settings and compression, highlighted historical-write decoding costs, and released the Go driver~\cite{redisBackfill}. Here, the uncompressed path exposes allocation and in-chunk movement costs directly.

Backward-Sort in Apache IoTDB exploits arrival delays during in-memory sorting and flushing~\cite{iotdb}, motivating separate measures of lateness share and distance. TimescaleDB's Hypercore stages query-visible changes to older columnstore data in a rowstore for later compression~\cite{hypercore}. These approaches operate at different storage layers; our comparison holds the mutable chunk interface constant to examine movement and scans.

\subsection{Implications for layout selection}
For RQ1, insertion depth distinguishes similar late-arrival shares in the synthetic sweep and ocean/Citi Bike replays; Linux preserves this contrast. Depth and occupancy must be measured per layout because boundaries can diverge.

For RQ2, fewer relocated bytes need not yield higher throughput: identifier shifts, inter-block moves and pivot updates have different costs. Linux slotted/rotated differences vary, while occupancy and reservation prevent a fixed memory ranking.

For RQ3, growth and iterator costs matter. The Apple Silicon common-scratch control largely removes the Citi Bike range-time gap, preserving boundaries and replies. Linux mixed throughput does not repeat that causal test.

\section{Limitations and conclusion}\label{sec:conclusion}
The broad evaluation and allocation controls use one Apple Silicon host; Linux validation covers three 256 KiB cases on one Xeon configuration. CPU, OS, compiler and allocator settings change together, so this is not an isolated architecture comparison. Dynamic frequency and scheduling limit small-gap claims. The two deep traces share an observatory; NOAA receipt times are minute-quantized, Citi Bike completions proxy arrivals, and queries are generated. Instrumented phase times differ in context from throughput timings. Final RSS does not decompose allocation or measure peak residency, and Linux process RSS was not measured. The cost framework is explanatory, not a calibrated predictor. Persistence, replication and alternative buffering policies remain outside scope.

Rotation improves writes over packed storage on deep ocean recoveries, including Ocean II on Linux; packed remains competitive on short suffixes. Slotted is a strong alternative. Growth, occupancy and iterator allocation modify local costs, so layout selection requires insertion depth, movement width, maintenance and query measurements alongside late-arrival percentage.

\paragraph{Artifacts.}
The \href{https://github.com/gnaphos/rotated-sort/tree/pvldb-linux-validation}{companion repository} provides the implementation and benchmark drivers. Diagnostic tables derive from archived trial CSVs. The source bundle records code and template revisions and includes the raw Linux trials, projected inputs and environment records.

\begin{acks}
We acknowledge the Ocean Observatories Initiative and the Woods Hole Oceanographic Institution OOI Program Management Office. The U.S. National Science Foundation supports the Ocean Observatories Initiative under Cooperative Agreement No. 2244833.
\end{acks}

\clearpage
\ifdefined\extendedversion\else
\balance
\fi
\bibliographystyle{ACM-Reference-Format}
\bibliography{references}
\end{document}